\documentclass[final,5p,times,twocolumn]{elsarticle}

\usepackage{amssymb}
\usepackage{hyperref}
\usepackage{amsmath}
\usepackage{mathtools}
\usepackage[font=small,skip=2pt]{caption}
\usepackage[font=small,skip=1pt]{subcaption}
\usepackage{cleveref}
\usepackage{xspace}
\usepackage{tikz}
\usepackage{tabularx}
\usepackage{array}
\usepackage{makecell}
\usepackage{balance}
\usepackage{siunitx}
\usepackage{multirow}
\usepackage{booktabs}
\usetikzlibrary{arrows.meta, positioning, calc,fit,backgrounds}
\usepackage[nohyperlinks,printonlyused,nolist]{acronym}
\usepackage[shortcuts]{extdash}

\usepackage{amsthm}            %
\theoremstyle{definition}
\newtheorem{definition}{Definition}
\newcommand{\approach}{MT2S\xspace}

\crefname{definition}{Definition}{Definitions}

\begin{acronym}
    \acro{CPR}{Consistency Preservation Rule}
    \acro{CU}{Consistency Preservation Update}
\end{acronym}

\journal{Information Systems}

\begin{document}

\begin{frontmatter}

\title{An Evaluation of Consistency-Aware Transactions}

\author[tum]{Zenon Zacouris\corref{cor1}}
\ead{zenon.zacouris@tum.de}
\author[kit]{Benedikt Jutz}
\author[kit]{Ralf Reussner}
\author[tum]{Maribel Acosta}

\cortext[cor1]{Corresponding author}

\affiliation[tum]{organization={Technical University of Munich},
            city={Munich}, country={Germany}}
\affiliation[kit]{organization={Karlsruhe Institute of Technology},
            city={Karlsruhe}, country={Germany}}

\begin{abstract}
Multi-model systems maintain multiple coupled models that semantically overlap.
To ensure cross-model consistency, multi-model systems need consistency-preservation rules (CPRs) to automatically update the semantically interdependent elements in overlapping models when one resource changes due to an edit operation. 
Under concurrency, these system-generated updates compete for the same model element, yet how the structure of the rules affects performance is not yet well understood.
We empirically investigate this and 
model multi-model systems as a directed graph with four parameters: the fraction of resources with CPRs, the average and maximum number of CPRs per resource, and target concentration.
To evaluate their impact, we extended \approach, a consistency-aware multi-model simulator under serializable two-phase locking, and we validated it against PostgreSQL.
Our results show that the fraction of resources with CPRs is the dominant factor. When it is high, cascading updates cause frequent aborts. Transactions then spend up to 95\% of their time in backoff; even when the number of cores is increased, throughput remains more than three times below the CPR-free baseline. 
The average number of CPRs per resource has a smaller effect, and the maximum number has none.
Concentrating CPR targets has little effect on throughput when the average number of triggered CPRs is low, but improves it when the average is high. 
Furthermore, the fraction of resources with a CPR and the average number of triggered CPRs amplify each other's effects. 
We repeat the experiments across various concurrency control and waiting protocols and find no significant changes in throughput.
To conclude, \approach and our current results can guide the design of CPRs and model boundaries in multi-model systems that must scale under concurrency.
\end{abstract}


\end{frontmatter}

\section{Introduction}

Enterprises have outgrown the single model~\cite{DBLP:books/mc/19/StonebrakerC14}. 
As systems grow more complex and teams collaborate more closely, the same concepts are captured across heterogeneous models and managed by multi-model database systems~\cite{10.1145/3323214, finkelstein1992viewpoints}. 
For decades, keeping these models consistent has been manual work, relying on expert knowledge and custom-built tools, but at the cost of serialized workflows~\cite{spanoudakis2001inconsistency, DBLP:conf/ism2/RabiserZ20}. 
Merging all models into a single underlying model avoids the problem in principle, but is impractical for heterogeneous, pre-existing models~\cite{meier2019single, klare2021enabling}. 
The answer is automation. 
Automatic consistency preservation lets the system itself generate the updates that restore consistency~\cite{klare2021enabling, beugnard10YearsModel2024}, and is increasingly seen as the way forward for large-scale multi-model systems~\cite{cicchetti2019multi, ratiu_reactive_2022, ALBERS2026113037}. 
Removing humans from the loop, however, also removes the serialization they imposed: system-generated updates from many concurrent transactions now compete for the same data.

Engineering projects typically consist of multiple teams that collaborate on a product. 
As each team works on a different part of the final product, they use their own software and models for their part. 
The International Council of Systems Engineering (INCOSE) views the "enormous fragmentation across the engineering tools" to be one of the main challenges in Systems engineering~\cite{incose2022vision}.
To ensure that the final product is coherent and producible, they need to communicate their requirements between the teams. 
An example of this appears in Cyber-Physical-System engineering, where multiple teams may work on a car tire. 
In this example, a certain team is responsible for the car's braking system, which is attached to the wheel; therefore, it is directly dependent on the wheel's diameter. 
The team working on the tire itself and the braking system team need a way to communicate their changes so that the tire and the braking system can function together.
We assume that these changes automatically trigger system-generated updates to propagate, for example, the updated wheel diameter. 

In this paper, we examine the impact of these system-generated changes on performance.
These system-generated changes are triggered by consistency-preservation rules (CPRs) defined between models.
When model A is changed, model B is updated accordingly to preserve consistency.
Since CPRs between resources form a directed graph, we focus on four parameters that control the shape of this graph:
(1)~the fraction of resources with a CPR defined,
(2)~the average number of triggered CPRs per resource,
(3)~the maximum number of triggered CPRs per resource, and 
(4)~the in-degree spread (i.e., all resources have a similar in-degree vs some very high in-degrees and many at zero).

To isolate the effects of the CPR graph on system performance, we fix the concurrency protocol for single transactions to Two-Phase Locking, which provides ACID guarantees~\cite{weikum2001transactional}, prioritizing consistency over concurrency.
Under concurrent execution, CPRs incur additional coordination costs per transaction.
More work per transaction likely leads to greater contention and earlier thrashing.
It is currently unknown how much and which properties of the CPR graph cause it.
A graph where few resources trigger many updates may behave very differently from a graph where the triggers are evenly spread.
We therefore study how the structure of the CPR graph affects the scalability of multi-model systems with automatic consistency preservation.

We implemented a configurable generator for the CPR graph in a multi-model simulator called \approach. 
Implementing this system in a simulator allows us to investigate the full design space of the CPR graph's performance effects, including sweeping through large numbers of different CPR graphs that would be impractical to set up manually. 
Furthermore, it isolates the effects of the CPR graph on scalability from any particular engine's implementation.

Previous scalability studies focused on single-model systems~\cite{10.1145/320071.320078, 131508, dandamudi1991locking, al-jumahImplementationModelingTwophase2000} or heterogeneous databases~\cite{128323, 10.1007/3-540-44743-1_11}, none of which support automatic consistency-preserving mechanisms.
One prior simulation study~\cite{raschid1994simulation} examined concurrent rule execution with per-rule average characteristics and a scalar fan-out, rather than a rule graph structure.
Furthermore, existing multi-model systems that support consistency-preserving updates typically restrict execution to sequential updates~\cite{beugnard10YearsModel2024, klare2021enabling} and therefore cannot be used to study concurrent execution.
Finally, our prior simulation study of such a system simplified the consistency-preservation rules to a single probability that triggered system-generated changes to random resources~\cite{10.14778/3750601.3750680}.
To the best of our knowledge, there has not been a large-scale performance evaluation of the impact of automatic cross-model consistency preservation on a multi-model system. 

Our analysis shows that the combination of the fraction of resources with a CPR and the average number of CPRs triggered per resource has the largest negative impact on performance under all contention scenarios. 
In these scenarios, most of the time is spent on abort backoff due to a high number of conflicts.
However, in the case of a high CPR target concentration, i.e., when many different CPRs point to the same resource, this negative impact is partially mitigated.
Furthermore, we find that the results are independent of any single concurrency control or waiting protocol.
Finally, we show that having a single expensive model yields the same results as having each model cost the average of the expensive model and the other models.
We conclude that to address the performance issues posed by a high CPR workload, we may reduce transaction length by extending methods such as transaction chopping to handle CPRs, or by adopting less restrictive execution semantics, such as BASE, which do not require immediate consistency.
On the other hand, for workloads with fewer CPRs, the performance issues could be resolved simply by adding more cores.

The remainder of this paper is organized as follows. 
\autoref{sec:preliminaries} discusses the background knowledge fundamental to our work. \autoref{sec:foundations} introduces the generator for the cascading CPR structures and the execution units for the CPRs. \autoref{sec:simulator} introduces the simulator, its design, and the validation against a Postgres baseline. \autoref{sec:eval} presents our analysis, followed by a discussion in \autoref{sec:discussion}. Finally, we survey related work in \autoref{sec:related_work} and conclude in \autoref{sec:conclusion}.

\section{Preliminaries}
\label{sec:preliminaries}
This section introduces the central concepts used throughout the paper.
We define transaction, a multi-model system, consistency-preservation rules, their relation to database triggers, and the two-phase locking protocol modeled in our simulator \approach.

\subsection{Transactions}
We use the transactional formalism to reason about updates.
A transaction~\cite{bernstein1987concurrency} is a unit of execution that accesses shared resources and is modeled as a partial order of operations over resources.

\begin{definition}[Transaction~\cite{bernstein1987concurrency}]
\label{def:transaction}
Let $\mathcal{D}$ be the set of resources.
A transaction $t$ is a partial order of operations of the form $r(x)$ (\textit{read operations}) or $w(x)$ (\textit{write operations}) operating over a resource $x \in \mathcal{D}$.
Formally, $t = (\mathrm{op},\ <)$, where $\mathrm{op}$ is the set of operations and $<$ is a partial order on $\mathrm{op}$.
\end{definition}

\subsection{Representing a Multi-Model System}
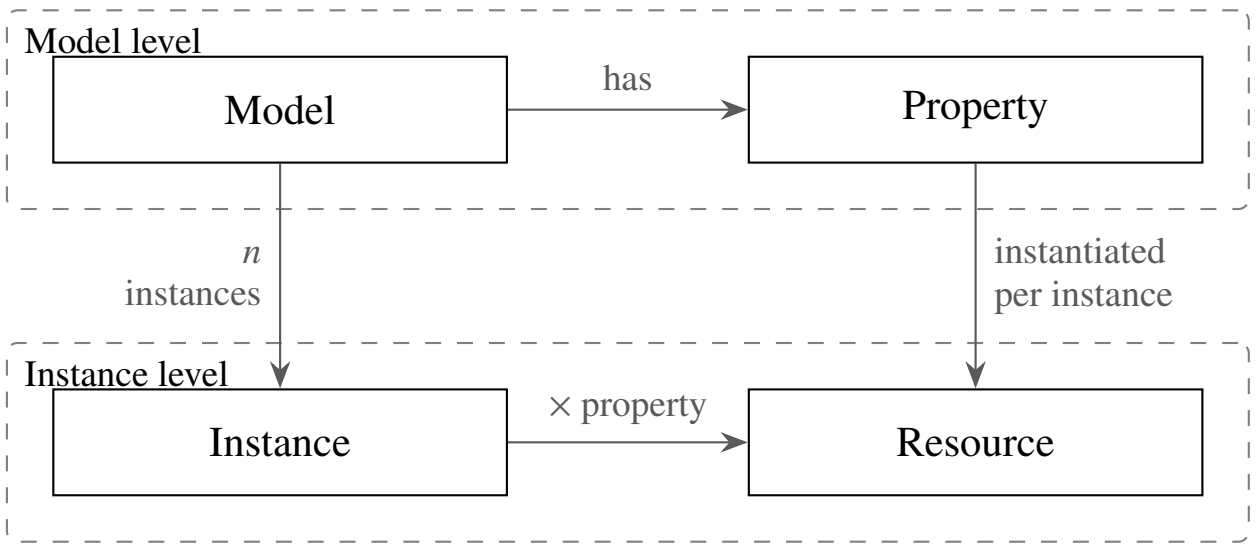
\begin{figure}[t]
\centering
\begin{tikzpicture}[
  font=\footnotesize,
  box/.style={draw, rectangle, minimum height=7mm, minimum width=30mm,
              align=center, inner sep=2pt},
  band/.style={draw, dashed, gray, rounded corners=2pt, inner sep=3mm},
  ar/.style={-{Stealth[length=1.8mm]}, gray!70!black},
  lbl/.style={font=\scriptsize}
]
\node[box] (model) at (0,0)      {Model};
\node[box] (prop)  at (4.6,0)    {Property};
\draw[ar] (model) -- node[above,lbl] {has} (prop);
\begin{scope}[on background layer]
  \node[band, fit=(model)(prop),
        label={[anchor=north west,lbl]north west:Model level}] {};
\end{scope}

\node[box] (inst) at (0,-2.2)    {Instance};
\node[box] (res)  at (4.6,-2.2)  {Resource};
\draw[ar] (inst) -- node[above,lbl] {$\times$ property} (res);
\begin{scope}[on background layer]
  \node[band, fit=(inst)(res),
        label={[anchor=north west,lbl]north west:Instance level}] {};
\end{scope}

\draw[ar] (model) -- node[left,lbl,align=right] {$n$\\instances} (inst);
\draw[ar] (prop)  -- node[right,lbl,align=left] {instantiated\\per instance} (res);
\end{tikzpicture}
\caption{A model defines properties; each model has $n$ instances. A resource,
the unit the engine locks, is an (instance, property) pair.}
\label{fig:model-instance}
\end{figure}

In this paper, we analyze multi-model systems; to this end, we require a general representation for the different models.
We adopt the representation by Klare et al.~\cite{klare2021enabling}.
\autoref{fig:model-instance} shows this representation; it differentiates between the type level, also referred to as the schema in databases, and the instance level, the actual data.
Each model has one or more properties that describe it.
Furthermore, each model has n instances.
A multi-model system is then a collection of such models.

\begin{definition}[Multi-Model System]
\label{def:mms}
A multi-model system is a pair $S = (\mathcal{M}, \mathcal{I})$, where $\mathcal{M} = \{M_1, \dots, M_n\}$ is a set of models, each with a disjoint set of properties, and $\mathcal{I} = \{1, \dots, N\}$ is a set of instances shared across all models.
\end{definition}

Each resource holds one property of an instance.
A resource is therefore defined as a pair (instance, property).
\begin{definition}[Resource]
\label{def:resource}
Let $S = (\mathcal{M}, \mathcal{I})$ be a multi-model system. A resource of $S$
is a pair of an instance $i \in \mathcal{I}$ and a property
$p \in \bigcup_j M_j$. We write $\mathcal{D}$ for the set of all resources of $S$.
\end{definition}

By distinguishing between the model level and the instance level, we can create rules that hold between the same instance of model X and model Y.
For example, if we have a model for a car's brake system and a model for a car's tire. 
Both of them model the same car, so they are the same instance.
If both models describe the tire diameter, we can create a model-level rule that says that when the tire diameter changes in one model, the other must be updated accordingly.
We refer to such rules as consistency-preservation rules (CPRs).

\begin{definition}[\acf{CPR}]
\label{def:cpr}
Let $\mathrm{op} = w(x)$ be a write operation on a resource $x = (a, p) \in \mathcal{D}$
with $p \in M_j$. A \ac{CPR} is modeled as a mapping
\(
CPR(\mathrm{op}) = \mathrm{op}_{system},
\)
where $\mathrm{op}_{system}$ is a set of write operations $w(y)$ on resources
$y = (a, q)$ with $q \in M_k$ and $k \neq j$.
\end{definition}

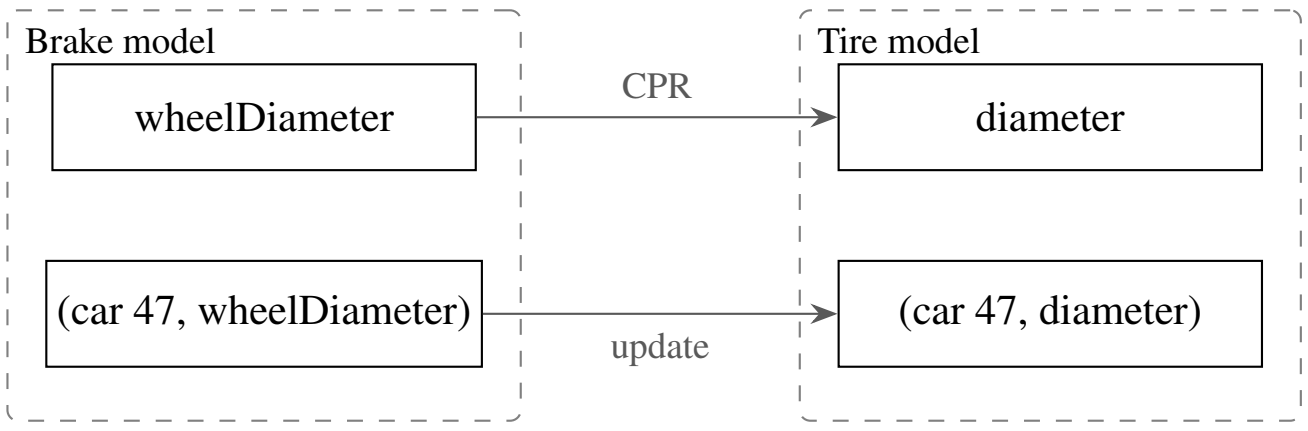
\begin{figure}[t]
\centering
\begin{tikzpicture}[
  font=\footnotesize,
  box/.style={draw, rectangle, minimum height=7mm, minimum width=28mm,
              align=center, inner sep=2pt},
  grp/.style={draw, dashed, gray, rounded corners=2pt,
              inner xsep=2.5mm, inner ysep=3.5mm},
  ar/.style={-{Stealth[length=1.8mm]}, gray!70!black},
  lbl/.style={font=\scriptsize}
]
\node[box] (pa) at (0,0)      {wheelDiameter};
\node[box] (ra) at (0,-1.3)   {(car 47, wheelDiameter)};
\begin{scope}[on background layer]
  \node[grp, fit=(pa)(ra),
        label={[anchor=north west,lbl]north west:Brake model}] {};
\end{scope}

\node[box] (pb) at (5.2,0)    {diameter};
\node[box] (rb) at (5.2,-1.3) {(car 47, diameter)};
\begin{scope}[on background layer]
  \node[grp, fit=(pb)(rb),
        label={[anchor=north west,lbl]north west:Tire model}] {};
\end{scope}

\draw[ar] (pa) -- node[above,lbl] {CPR} (pb);
\draw[ar] (ra) -- node[below,lbl] {update} (rb);
\end{tikzpicture}
\caption{A CPR is defined between the diameter properties of two models, and evaluated per instance.}
\label{fig:cpr-crossmodel}
\end{figure}

CPRs are defined once on the type level and then are applied to any instances of the models they apply to.
\autoref{fig:cpr-crossmodel} shows such a CPR defined between a brake model and a tire model on the type level. 
Whenever the property \texttt{wheelDiameter} is changed on the brake model, the property \texttt{diameter} has to be updated in the tire model.
This CPR applies per instance; i.e., only writes to an instance describing the same car will trigger changes in the other instance.
Furthermore, CPRs are defined only between models, since their purpose is to restore cross-model consistency.
We adopt the CPR definition from Klare et al.~\cite{klare2021enabling}. 

As in Vitruvius~\cite{klare2021enabling}, the termination of triggered CPRs is the responsibility of the rule author; therefore, we assume that CPR closures are finite. 
Additionally, each CPR has a precondition that prevents it from firing when that precondition is already met.
Mathematically, a CPR is a mapping from one set of operations (that target some resource) to another, subject to certain preconditions.
Multiple \acp{CPR} form a graph, in which the single models are the vertices and the edges represent a CPR between them.
We explain how we can generate many variations of such a CPR graph in \autoref{sec:cpr-graph}.

CPR-like concepts are already used in systems such as active databases, which use triggers of the form ECA (event, condition, action~\cite{DAYAL1988150}), as well as in deferred view maintenance~\cite{10.1145/235968.233364}.

\subsection{Triggers in Databases} 
Triggers in databases are governed by ECA rules. 
ECA stands for Event, Condition, Action~\cite{DAYAL1988150}. \textit{Event} refers to an event whose occurrence triggers the rule, a \textit{Condition} is a predicate over the state evaluated when the rule is triggered, and an \textit{Action} is an arbitrary sequence of operations, which is executed if the condition holds.

A CPR is a specific instantiation of an ECA rule whose event is the application of some operation, whose condition is a violation of a consistency relation, and whose action is a delta, without a specified execution semantics.

Two common choices for the execution semantics of ECA rules are immediate/deferred and coupled/decoupled~\cite{HSU1988171}.
\begin{itemize}
    \item \textit{Immediate} actions are executed as soon as they are triggered.
    \item \textit{Deferred} actions are performed when the triggering transaction finishes execution. 
    \item \textit{Coupled} actions belong to the same atomic unit as their trigger. 
    \item \textit{Decoupled} actions are executed as their own atomic units.
\end{itemize}

In short, transactions may trigger changes that are to be executed with the transaction in the transactional system.
To ensure they can run safely, we aim for serializability, i.e., the transactions and their triggered changes should execute as if they are executing serially.

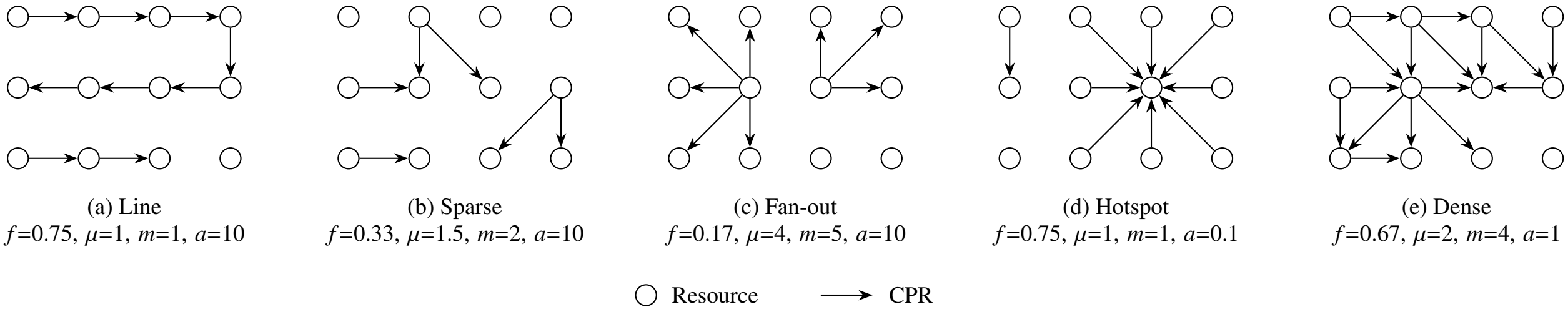
\begin{figure*}[t]
\centering
\begin{tikzpicture}[
    res/.style={circle, draw, fill=white, inner sep=0pt, minimum size=2.2mm, line width=0.4pt},
    cpr/.style={-{Stealth[length=1.5mm,width=1.1mm]}, line width=0.4pt},
    lbl/.style={font=\scriptsize, align=center, anchor=north},
]
\newcommand{\cprnodes}{%
  \foreach \k [evaluate=\k as \c using {int(mod(\k-1,4))},
               evaluate=\k as \r using {int(2-floor((\k-1)/4))}] in {1,...,12}
    \node[res] (n\k) at (\c*\grid,\r*\grid) {};}
\def\grid{0.75}
\def\pitch{3.5}

\begin{scope}[xshift=0*\pitch cm]
  \cprnodes
  \foreach \s/\t in {n1/n2,n2/n3,n3/n4,n4/n8,n8/n7,n7/n6,n6/n5,n9/n10,n10/n11}
    \draw[cpr] (\s) -- (\t);
  \node[lbl] at (1.125,-0.3) {(a) Line\\$f{=}0.75,\,\mu{=}1,\,m{=}1,\,a{=}10$};
\end{scope}

\begin{scope}[xshift=1*\pitch cm]
  \cprnodes
  \foreach \s/\t in {n2/n6,n2/n7,n5/n6,n8/n11,n8/n12,n9/n10}
    \draw[cpr] (\s) -- (\t);
  \node[lbl] at (1.125,-0.3) {(b) Sparse\\$f{=}0.33,\,\mu{=}1.5,\,m{=}2,\,a{=}10$};
\end{scope}

\begin{scope}[xshift=2*\pitch cm]
  \cprnodes
  \foreach \s/\t in {n6/n1,n6/n2,n6/n5,n6/n9,n6/n10,n7/n3,n7/n4,n7/n8}
    \draw[cpr] (\s) -- (\t);
  \node[lbl] at (1.125,-0.3) {(c) Fan-out\\$f{=}0.17,\,\mu{=}4,\,m{=}5,\,a{=}10$};
\end{scope}

\begin{scope}[xshift=3*\pitch cm]
  \cprnodes
  \foreach \s/\t in {n2/n7,n3/n7,n4/n7,n6/n7,n8/n7,n10/n7,n11/n7,n12/n7,n1/n5}
    \draw[cpr] (\s) -- (\t);
  \node[lbl] at (1.125,-0.3) {(d) Hotspot\\$f{=}0.75,\,\mu{=}1,\,m{=}1,\,a{=}0.1$};
\end{scope}

\begin{scope}[xshift=4*\pitch cm]
  \cprnodes
  \foreach \s/\t in {n1/n2,n1/n6,n2/n3,n2/n6,n2/n7,n3/n7,n3/n8,n4/n8,
                     n5/n6,n5/n9,n6/n7,n6/n9,n6/n10,n6/n11,n8/n7,n9/n10}
    \draw[cpr] (\s) -- (\t);
  \node[lbl] at (1.125,-0.3) {(e) Dense\\$f{=}0.67,\,\mu{=}2,\,m{=}4,\,a{=}1$};
\end{scope}

\begin{scope}[yshift=-1.45cm, xshift=2*\pitch cm-0.4cm]
  \node[res] (lr) at (0.05,0) {};
  \node[font=\scriptsize, anchor=west] at (0.2,0) {Resource};
  \draw[cpr] (1.9,0) -- (2.45,0);
  \node[font=\scriptsize, anchor=west] at (2.5,0) {CPR};
\end{scope}
\end{tikzpicture}
\caption{CPR graphs produced by different generator settings over the same 12 properties.}
\label{fig:cpr-generator-examples}
\end{figure*}
\subsection{Two-Phase Locking}
To ensure the serializability of the transaction and its CPRs, regardless of the selected execution semantics, we employ two-phase locking.
\emph{Two-phase locking}~\cite{2pl} performs locking by separating the process into two distinct phases: lock acquisition and lock release. Once a transaction releases a lock, it cannot acquire any new locks.
\emph{Strong Strict Two-Phase Locking (SS2PL)~\cite{breitbart1991rigorous}} is a variant of 2PL, where locks are acquired as needed, but all locks are required to be held until commit or abort.
However, deadlocks may still occur when using plain 2PL. 
To prevent deadlocks, stricter concurrency protocols are used, such as \emph{Conservative Two-Phase Locking (C2PL)}~\cite{bernstein1987concurrency}.
This is a variant of 2PL in which all required locks must be acquired before a transaction can begin executing.
Deadlocks under 2PL can also be prevented by waiting protocols.

\subsection{Waiting Protocols}
Waiting protocols prevent deadlocks by preventing potential cycles from forming in the waits-for graph.

\emph{No wait~\cite{tay1985mean}} aborts a transaction if it gets blocked by another transaction while trying to acquire any lock.

\emph{Wait-die~\cite{rosenkrantz1978system}} is an example of a timestamp-based waiting protocol. Each transaction is given a timestamp when it starts, which is used to determine its age; this timestamp is stable under restarts. Under wait-die, if the requesting transaction is younger than the blocking transaction, it is aborted. Vice versa, the older one waits.
 
\emph{Wound-wait~\cite{rosenkrantz1978system}} is another example of a timestamp-based waiting protocol. Under wound-wait, if the requesting transaction is younger than the blocking transaction, it will wait. Vice versa, the holder gets aborted.

The  \emph{cautious waiting protocol}~\cite{10.1145/132271.132275} works as follows:
(a) if lock acquisition fails, the transaction becomes blocked,
(b) if lock acquisition fails and the lock holder is itself blocked, the requesting transaction is aborted.

\section{Foundations of Automatic Consistency Preservation}
\label{sec:foundations}

In this section, we introduce a method for generating a structured representation of the consistency relationships within a system.
In multi-model systems, multiple models may describe overlapping resources, and CPRs are defined between properties to capture these dependencies.
Since a property may participate in multiple CPRs targeting properties across different models, these relationships form a directed graph which we call \textit{the CPR graph}.
Therefore, in this work, the CPR graph structure determines how consistency-preserving work propagates through the system (\autoref{sec:cpr-graph}).

Next, we introduce consistency-preservation updates (CUs), which serve as the execution unit for system-generated changes.
CUs are generated dynamically during execution and may, in turn, trigger further CUs, causing the consistency-preserving workload to expand at runtime.
How this workload is executed depends on the transaction semantics.
Under ACID semantics, this raises the question of whether CUs should be part of the triggering transaction's atomic unit or execute independently (\autoref{sec:cu-acid}).

Finally, we discuss the potential deadlock risks introduced by the dynamic generation of CUs and select a deadlock-free combination of two-phase locking and cautious waiting (\autoref{sec:deadlock-prevention}).

Together, these foundations form the basis for the simulator design detailed in \autoref{sec:simulator}.

\subsection{Generating Consistency Preservation Rules}
\label{sec:cpr-graph}
Since CPRs can be defined between any two properties across models, the consistency relationships in a multi-model system naturally form a directed graph $G = (V, E)$, where $V$ is the set of properties and $E$ is the set of CPRs between them.
We refer to this structure as the \textit{CPR graph}.
Alternatively, we could simulate the CPRs by probabilistically triggering them, but since this CPR graph is defined once at the type level and reused, instances of the same model can exhibit different cascading patterns.

Real multi-model systems vary widely in the structure of their consistency dependencies.
Some systems have sparse, localized CPRs, while others have dense clusters of them.
To enable systematic performance analysis across different system configurations, we parameterize the CPR graph along four dimensions:
\begin{enumerate}
    \item CPR fraction $f$, the fraction of properties with outgoing CPRs, capturing how widely consistency dependencies are distributed;
    \item Maximum $m$, the maximum outgoing CPR degree, bounding the worst-case propagation per property; 
    \item Fan-out $\mu \leq m$, the average outgoing CPR degree among properties with at least one CPR, capturing how many updates a single change typically triggers;
    \item Concentration $\alpha$, the initial attractiveness~\cite{dorogovtsev2000structure} parameter, which, together with the property in-degree, governs the spread of incoming CPRs across properties.
\end{enumerate}

With these four parameters, we are able to describe various topologies that capture different propagation structures that can occur in real-world systems. 
The \textit{line} topology (in-degree $\leq 1$ and $m \leq 1$) models simple linear CU dependency chains; the \textit{fan-out} topology (high out-degree: $\mu/|\mathcal{D}|$) models properties whose changes propagate widely across models; and the \textit{hotspot} topology (high in-degree) models properties frequently targeted by CUs from many sources.
\autoref{fig:cpr-generator-examples} illustrates a subset of the different possible topologies that can be generated using different parameter settings.
The example graphs do not include any cycles; however, these may occur in the generated CPR graphs.

To generate a CPR graph with the desired characteristics, 
$f$ decides how many properties have at least one outgoing CPR. 
Each property with at least one outgoing CPR is then assigned a degree by sampling from a bounded distribution.

\paragraph{Sampling outgoing CPRs} To sample outgoing CPR degrees within these bounds, we use a binomial distribution. This lets us directly sample the number of outgoing CPRs a given property should have, rather than sampling a binary yes/no $m$ times, with probability $p$ of a yes.
Formally,
\(
k = 1 + \mathrm{Binomial}(m-1, p)
\) where
\(
p = \frac{\mu - 1}{m - 1}
\).
This guarantees
\(
1 \leq k \leq m
\)
and
\(
\mathbb{E}[k] = \mu
\).
This distribution allows independent control over the average and maximum degree while keeping sampling tractable. 
Yet, this only controls the number of outgoing CPRs; it does not determine which properties they will point to.

\paragraph{Sampling incoming CPRs} 
We select the target of each CPR by \textit{preferential attachment}~\cite{barabasi1999emergence}, i.e., a property is chosen with probability proportional to the number of incoming CPRs it already has. 
Since all properties start at an in-degree of zero, we add a constant \textit{initial attractiveness} $\alpha$~\cite{dorogovtsev2000structure}, giving probability proportional to (in-degree + $\alpha$). 
In short, we generate our CPR graph by sampling the edges between pairs of properties $(r_1, r_2)$, where $r_1$ is selected as a property with at least one outgoing edge, whose exact edge count was sampled using the binomial distribution, and $r_2$ is the property selected through preferential attachment.

The CPR graph determines which properties are affected when a transaction executes, and how much consistency-preserving work is generated. 
CPRs fire on a precondition indicating cross-model inconsistency. Each property is repaired at most once per transaction: the first CPR targeting it restores consistency, so the precondition no longer holds for subsequent CPRs targeting the same property.
However, CPRs are only the rule part that triggers the changes; there is no execution unit.
To this end, we introduce consistency-preservation updates (CUs), which serve as the execution units for the triggered operations.

\subsection{Executing Consistency Preservation Rules}
\label{sec:cu-acid}
Since CPRs trigger arbitrary sets of operations, we require a way to reason about their execution. 
To this end, we formalize these operations as a consistency-preserving update that mirrors the structure of a transaction.
Furthermore, we discuss how the resulting \acp{CU} are integrated into transaction execution under ACID execution.
\begin{definition}[\acf{CU}]
\label{def:cu}
A consistency\-/preserving update is a set of operations produced by a \ac{CPR}, together with a partial order over these operations.
Formally,
\(
CU := (\mathrm{op}_{system}, <_{CU}),
\)
where $\mathrm{op}_{system}$ is the set of triggered operations and $<_{CU}$ is a partial order on $\mathrm{op}_{system}$.
\end{definition}

As CUs propagate along edges in the CPR graph $G$, they may trigger further CUs, dynamically expanding the resource footprint of a transaction beyond its original scope.
This makes lock acquisition under ACID more challenging.
We consider two options for integrating CUs into ACID execution~\cite{HSU1988171}:

\paragraph{Decoupled vs Coupled \acp{CU}.}
In the \emph{decoupled} case,  each \acp{CU} is treated as a separate transaction. In this case, the triggering transaction may commit before all triggered \acp{CU} complete, exposing temporary inter-model inconsistencies.
Furthermore, independently executing \acp{CU} may conflict with their parent transaction.
If a subsequent \ac{CU} aborts, previously committed parent and \ac{CU} transactions may require rollback, resulting in cascading aborts and externally visible inconsistent states.
In the \emph{coupled} case, 
the parent transaction commits only after all triggered \acp{CU} complete.
If any \ac{CU} fails, the parent transaction and all triggered \acp{CU} are rolled back together.
In this way, all operations execute within a single atomic unit.
This preserves atomicity and avoids cascading aborts across committed transactions. Thus, we opt for \textit{coupled} execution of \acp{CU}.

\paragraph{Immediate vs. Deferred \acp{CU}.}
When triggering CPRs \emph{immediately} while the parent transaction is still running, the CUs will attempt to acquire locks and, if unsuccessful, get blocked immediately, thereby halting all active progress of the parent transaction. Furthermore, this would allow interleaving of the transaction's operations with the CUs. 
This would lead to inefficient and unpredictable executions. 
By \emph{deferring} the execution of the CPRs until the parent has finished execution, we know that (i)~the parent execution is not impacted by conflicting CUs, and (ii) ~that the parent executes strictly before the CPRs.
Therefore, we opt for \textit{deferred} execution of \acp{CU}.  

We define a transaction, together with its triggered \textit{coupled} and \textit{deferred} CUs, as a multi-model transaction.

\begin{definition}[Multi-Model Transaction]
\label{def:tg}
A multi-model transaction (MMT) consists of a parent transaction with zero or more consistency updates (CUs). 
Each CU, which is a transaction itself, is combined into a single transaction with the parent (\textit{coupled}).
These CUs are triggered at the end of the parent's execution (\textit{deferred}). 
\end{definition}

In summary, under ACID, our simulator treats a multi-model transaction the same as a regular, single transaction, despite its dynamically expanding resource footprint.

\subsection{Execution Without Deadlocks}
\label{sec:deadlock-prevention}
To simplify the execution model, we use a deadlock-free concurrency protocol. 
Our goal is to analyze the performance impact of the CPR graph's parameters.
Deadlock detection and victim selection strategies would introduce additional parameters that could impact performance.
To this end, we employ Conservative Two-Phase Locking (C2PL) to lock the accessed resources.
C2PL requires that all locks be acquired up front and held until commit.
Since the CPR graph is known in advance, we can compute the set of necessary locks for a multi-model transaction.
However, this set of locks is an overapproximation, as it cannot take the current state of the system or its preconditions into account, which would require exclusive access to all required resources.
This way, we can acquire all locks upfront and prevent deadlocks.

Still, this requires more locks than necessary; therefore, we also allow for a claim-as-needed approach for CPRs.
However, this introduces the possibility of deadlocks.
To prevent deadlocks under this concurrency control protocol, we implement various waiting protocols.
These include no-wait, wait-die, wound-wait, and cautious waiting.

\begin{figure*}[t!]
    \begin{subfigure}[t]{0.29\textwidth}
        \centering
        \includegraphics[width=\textwidth]{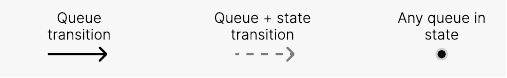}
    \end{subfigure}
    \begin{subfigure}[t]{0.7\textwidth}
        \includegraphics[width=\textwidth]{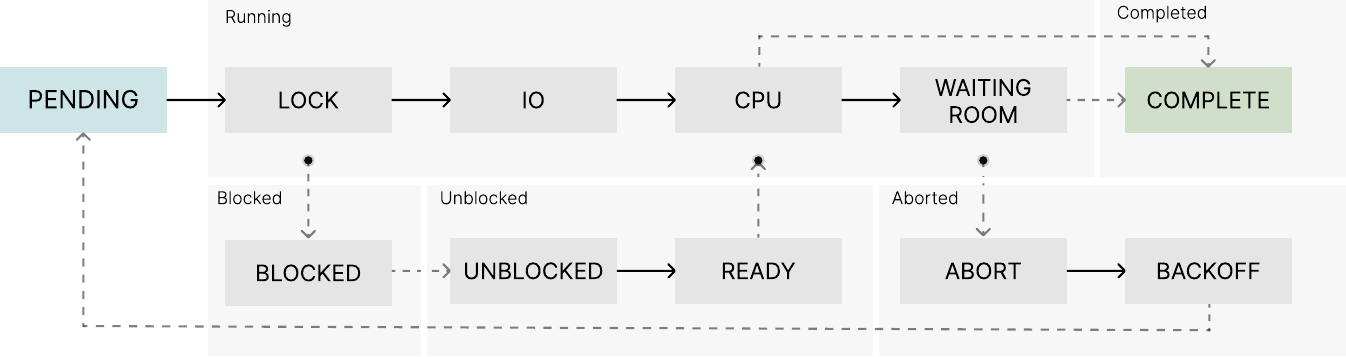}
        
    \end{subfigure}
    \caption{Queueing flow under ACID execution}
    \label{fig:queues_diagram}
\end{figure*}

\section{Consistency-Aware Multi-Model System Simulator Test-Bed}
\label{sec:simulator}

As Stonebraker and Çetintemel~\cite{DBLP:books/mc/19/StonebrakerC14} hypothesized for single-model database systems, one size does not fit all. 
We agree with this sentiment and see the proliferation of multi-model database systems~\cite{10.1145/3323214}.
However, multi-model databases lack multi-model transactional support~\cite{10.1145/3323214} and assume that copies of the same data exist across different data models~\cite{10.1007/978-3-030-14177-6_2}. 
Since multi-model systems oftentimes have cross-model dependencies, these need to be taken into account when considering system-wide consistency.
To this end, we investigate such a system with automatic cross-model consistency preservation. 
We execute this preservation work as consistency-preserving updates alongside the transactions. 
Furthermore, we study the strictest form of concurrent transaction processing, namely, serializable execution.
Each multi-model transaction restores cross-model consistency through its CUs, and serializability extends that to concurrent execution.

We conducted our analysis using \approach~\cite{10.14778/3750601.3750680}, a simulator capable of modeling arbitrary multi-model systems.
We extended this simulator to support the described formalism of multi-model systems with cross-model consistency:
Properties and the \acfp{CPR} form a CPR graph, 
original transactions are executed under the C2PL protocol with cautious waiting,
Furthermore, CUs (previously bookkeepers) are now part of the parent transaction's atomic unit, rather than being separate transactions.
\acp{CU} execution is deferred after the parent transaction executes,
and the commit of a multi-model transaction is coupled to the commit of all \acp{CU}.
Finally, the queueing model has been extended to support abort backoff delays and a ready queue to reintroduce unblocked transactions into the system.

The motivation for using a simulator is twofold.
Through simulation, we can ensure the execution is engine-agnostic, i.e., the performance results are not muddied by any specific engine implementation.
Furthermore, a simulator allows us to efficiently explore hundreds of CPR graphs under various configurations.
We now describe the simulator architecture, the transaction model, and the execution model used in this study.

\subsection{System Architecture}

The system \approach consists of two parts: the CPR graph generator and the simulator engine.
The CPR graph generator can produce any CPR graph within the parameter space spanned by the CPR fraction, average number of triggered CPRs, maximum number of triggered CPRs, and the in-degree concentration, as described in \autoref{sec:cpr-graph}, using the properties as vertices and the CPRs as edges.
\approach is modeled after the database simulator by Ries and Stonebraker~\cite{10.1145/320071.320078}, adapted to match the requirements of modern database systems and to include multiple models and CPRs.

The simulator engine uses the CPR graph as input and runs the simulation using the parameters described in \autoref{sec:experimental-setup}.

\subsection{Transaction Model}
All transactions in \approach consist of sets of reads and writes to resources. These transactions may be read-only or contain a mixture of read and write operations. 
In our model, only write operations may trigger CPRs, since these indicate a change that can trigger a rule.
The resulting \acp{CU} are modeled in the same way; however, they consist only of write operations, since they represent changes required to restore consistency.

\subsection{Execution Model}
\paragraph{Scheduling}
The scheduler component determines when transactions are introduced or re-enter the system and in which order they are processed.
Incoming multi-model transactions are admitted in a first-in, first-out (FIFO) order.
Aborted multi-model transactions are also reintroduced 
using FIFO; however, they wait for a 90 ms delay (for the sensitivity analysis, see \autoref{sssec:backoff-delay}), which doubles with each retry, capped after 8 doublings, to prevent livelock.
CUs enter the system at the front of the pending queue (LIFO) because we argued that this minimizes the parent's waiting time. 
However, a comparison of LIFO (entering at the front of the pending queue) and FIFO (entering at the back of the pending queue) in low- and high-contention configurations has shown that the choice does not affect throughput.
Similarly, unblocked multi-model transactions are reintroduced with priority, allowing them to bypass the pending queue.
If the system is at full capacity, these multi-model transactions are placed in a ready queue and remain there until capacity becomes available.

\paragraph{Locking and deadlock prevention}
\approach employs a deadlock-free combination of a locking scheme and a waiting protocol.
The parent transaction uses Conservative Two-Phase Locking (C2PL)~\cite{bernstein1987concurrency} together with the cautious waiting protocol~\cite{10.1145/132271.132275}.
C2PL is applied only to the parent transaction, since \acp{CU} are launched dynamically and cannot acquire all required locks up front.
\acp{CU} instead follow the strong strict 2PL protocol~\cite{2pl}.

Per-operation costs are derived from PostgreSQL measurements: an operation costs \SI{4.28}{\micro\second} of CPU,
a lock acquisition and release \SI{0.4}{\micro\second}, each CU a fixed \SI{13.2}{\micro\second}, and a commit \SI{16.4}{\micro\second} of IO (one WAL flush shared by group commit), during which locks are held.
Rolling back an aborted transaction costs the same as the cost of the operations on the resources it wrote.
Service times are deterministic and independent of load.

\paragraph{ACID queue workflow}
\autoref{fig:queues_diagram} illustrates the queue-level workflow.
Transactions enter the system through the pending queue and, once admitted, transition to \textsc{Running}.
They acquire the required locks, perform I/O and CPU processing, and then either complete immediately or wait in the \textsc{Waiting Room} for the remainder of their multi-model transaction.
In accordance with the deadlock-prevention protocol, they may transition to the \textsc{Aborted} state and then enter the exponential \textsc{Backoff} phase.
Once all members of the multi-model transaction have finished, the transaction transitions to \textsc{Completed}.
\paragraph{Multiprogramming level}
\approach enforces a multiprogramming level (MPL) that bounds the number of concurrently admitted multi-model transactions.
The limit applies to multi-model transactions as a whole: within a single transaction, the CUs share the transaction's locks and may execute concurrently on different processors.

\begin{figure}[t]
    \centering
    \includegraphics[width=\linewidth]{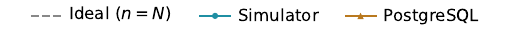}\\[2pt]
    \begin{subfigure}[b]{0.447\linewidth}
        \includegraphics[width=\linewidth]{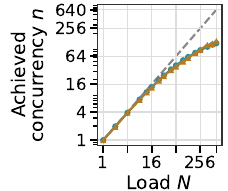}
        \caption{$k$ = 10}
        \label{fig:postgres-validation-k10}
    \end{subfigure}\hfill
    \begin{subfigure}[b]{0.268\linewidth}
        \includegraphics[width=\linewidth]{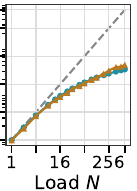}
        \caption{$k$ = 25}
        \label{fig:postgres-validation-k25}
    \end{subfigure}\hfill
    \begin{subfigure}[b]{0.268\linewidth}
        \includegraphics[width=\linewidth]{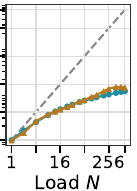}
        \caption{$k$ = 50}
        \label{fig:postgres-validation-k50}
    \end{subfigure}
    \caption{\approach (simulator) vs. Postgres: Contention patterns when scaling the number of concurrent transactions in the system}
    \label{fig:postgres-validation-t-only}
\end{figure}

\subsection{\approach vs. Real System}
\paragraph{Validation against PostgreSQL}
To demonstrate that using \approach yields results comparable to those of a real system, we compared its lock contention with PostgreSQL version 16.15 on an Intel Core i7-1355U (10 cores, 12 threads), 16 GB RAM, Windows 11.
Contention is important because it directly relates to one of the main metrics in the performance analysis of transactional systems: throughput.
Throughput can be approximated by \textsf{$n$ / service time}, where $n$ is the number of concurrently running transactions and \textsf{service time} is the time each transaction takes to execute. 
To ensure that \approach models throughput accurately across different contention scenarios, we investigate how much concurrency we can achieve, given $N$ transactions, each requesting $k$ locks from $D$, and compare this to Postgres.

Postgres has no built-in all-or-nothing lock acquisition; to have an apples-to-apples comparison, we implemented C2PL using advisory locks on resources.
Acquisition is done by attempting to acquire all locks in ascending order.
Although advisory locks do not prevent other transactions from writing locked resources, we ensure that each transaction runs only after acquiring all its locks.
On failure, a transaction releases all of its locks.

Both systems are configured to allow up to 700 concurrently active transactions.
In the simulator, each transaction occupies its processors for its service time.
In PostgreSQL, we emulate this by having each transaction sleep for the same duration while holding its locks, which lets hundreds of transactions be active at once on a 10-core machine.

\autoref{fig:postgres-validation-t-only} shows how the number of transactions holding their locks increases with an increased load $N$. For all of the measured transaction sizes $k$, the contention curves line up closely, with only a small divergence at very high load $N$. 
This divergence can be attributed to Postgres not acquiring locks atomically. Therefore, each failed attempt to acquire a lock briefly holds up to k-1 locks. 

With MT2S validated against PostgreSQL, we now describe the experimental setup for our analysis of the CPR graph parameters. 

\section{Evaluation}
\label{sec:eval}
We now present our evaluation and analysis of the four CPR graph parameters (\autoref{sec:foundations}) using \approach (\autoref{sec:simulator}).
We first examine the impact of contention on throughput, given varying CPR graphs in \autoref{sec:contention}. 
To understand why the throughput changes, rather than just how, we inspect the time spent by transactions in different parts of the system in \autoref{sec:contention-breakdown}.
As CPRs are triggered by writes, we study the impact of changing the fraction of update transactions in \autoref{sec:update-fraction}.
Next, we investigate how CPR workload throughput scales with the number of cores in \autoref{sec:scalability}.
Since transaction length affects the number of required locks per transaction, we investigate whether this exacerbates the effects of CPRs in \autoref{sec:transaction-length}.
Finally, after studying the effects of the CPR graph parameters in isolation, we measure their pairwise interactions in section \autoref{sec:parameter-interactions}.

\subsection{Experimental Setup}
\label{sec:experimental-setup}
\paragraph{Workload.} The system consists of 512,200 resources (10 models with 20 properties each, across 2,561 instances) and uses one lock per resource. 
The base transaction length $k$ is 10 operations. 
Half of the transactions are read-only; update transactions consist of 5 reads and 5 writes. 
Furthermore, contention is defined using a Zipf distribution over instance IDs, with $\theta = 0.5$ by default. 
Only writes (changes) can trigger CPRs, and CU operations are always writes (meant to restore a cross-model inconsistency introduced by a prior write).
During the experiments, we vary the CPR fraction $f$, the average number of triggered CPRs $\mu$, the maximum number of triggered CPRs $m$, the contention $\theta$, and the transaction length $k$, while keeping the others at their base values.
The base parameters for the CPR graph are $f = 0.25$, $\mu = 2$, $m = 5$, $\alpha = 1.0$.

Finally, we use 24 cores as the default value, and we set the multiprogramming level (MPL) to 192.
The reasoning behind the MPL of 192 is twofold.
First, to ensure a stable no-CPR baseline we can compare against, we ensured that the system was capacity-bound.
To this end, we tested different MPLs (48, 96, 192) to evaluate throughput across different contention levels and fraction of read/write transactions.
We found that the throughput of the no-CPR baseline at MPL = 192 was unaffected by changes in contention or in the fraction of read/write transactions.
For MPLs of 48 and 96, the no-CPR baseline throughput still fluctuated when varying contention or the read/write fraction.
Second, the peak throughput occurs at MPL = 48 (2x the number of cores). 
However, the simulator's aim is to analyze the performance impact of introducing CPRs into the system, not to find the optimal throughput.

\paragraph{Measurements} Each simulation runs for 60 seconds of simulated time, where the first 10 seconds are a warmup, followed by a 50-second measurement. The throughput is defined over the number of multi-model transactions that commit during the measurement window. We run each configuration with 5 seeds and report the mean over these 5 seeds, with min--max bands.

Throughput is measured by the number of transactions completed after the warm-up period.
When a transaction aborts, it restarts after a certain backoff period.

\subsection{Contention}
\label{sec:contention}
\begin{figure}[t]
  \includegraphics[width=\linewidth]{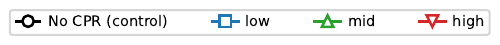}\\[3pt]
  \begin{subfigure}[b]{0.49\linewidth}
    \includegraphics[width=\linewidth]{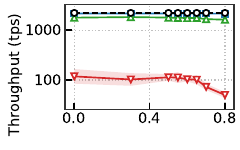}
    \caption{CPR fraction $f$.\\ low=0.05; mid=0.25; high=0.80}
    \label{fig:theta-throughput-a}
  \end{subfigure}\hfill
  \begin{subfigure}[b]{0.49\linewidth}
    \includegraphics[width=\linewidth]{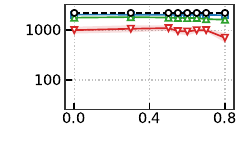}
    \caption{CPR fan-out $\mu$. \\ low=1; mid=2; high=4}
    \label{fig:theta-throughput-b}
  \end{subfigure}

  \begin{subfigure}[b]{0.49\linewidth}
    \includegraphics[width=\linewidth]{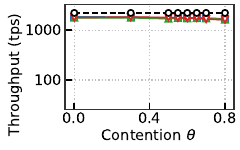}
    \caption{Max. outgoing CPR $m$. \\ low=2; mid=3; high=5}
    \label{fig:theta-throughput-c}
  \end{subfigure}\hfill
  \begin{subfigure}[b]{0.49\linewidth}
    \includegraphics[width=\linewidth]{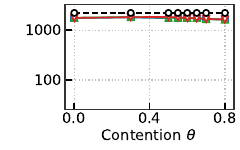}
    \caption{CPR concentration $\alpha$. \\ low=100; mid=1.0; high=0.05}
    \label{fig:theta-throughput-d}
  \end{subfigure}
  \caption{Throughput versus contention level $\theta$. Lines show the mean over 5 seeds; shaded
    bands show the min--max range. The individual captions show the low/med/high configurations for each parameter.}
  \label{fig:theta-throughput}
\end{figure}
When transactions try to read or write to the same resource, this is referred to as contention.
Since contention has a large impact on database performance, the first experiment measures the effect of increasing contention when varying the CPR graph parameters.
This experiment uses transactions consisting of 10 operations, with half read-only and the other half containing 50\% writes.
We vary the contention parameter $\theta$, which impacts the data access patterns of transactions. 
The system is configured with 24 cores, and each reported result is the average over 10 runs varying only the random seeds for resource selection and CPR graph generation.
 \begin{figure*}[t]
  \centering
  \includegraphics[width=0.9\textwidth]{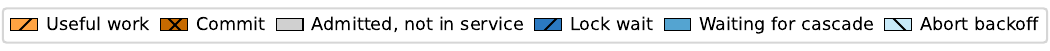}\\[4pt]
  \begin{subfigure}[b]{0.3\textwidth}
    \includegraphics[width=\linewidth]{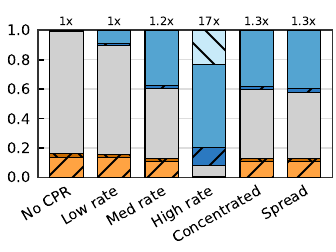}
    \caption{No contention ($\theta = 0$)}
    \label{fig:breakdown-a}
  \end{subfigure}\hfill
  \begin{subfigure}[b]{0.30\textwidth}
    \includegraphics[width=\linewidth]{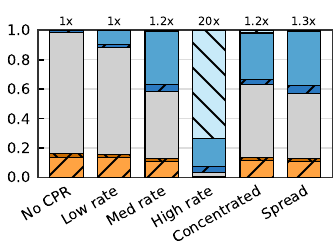}
    \caption{Medium contention ($\theta = 0.5$)}
    \label{fig:breakdown-b}
  \end{subfigure}\hfill
  \begin{subfigure}[b]{0.30\textwidth}
    \includegraphics[width=\linewidth]{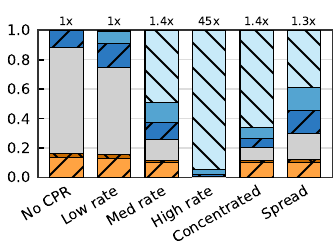}
    \caption{High contention ($\theta = 0.8$)}
    \label{fig:breakdown-c}
  \end{subfigure}
  \caption{Breakdown of total transaction time by phase, 24 cores, MPL 192, 5 seeds. Low, med, and high rates are the CPR trigger rates $f \in (0.05, 0.25, 0.80)$, and concentrated ($\alpha = 0.05$) and spread ($\alpha = 100$) indicate the CPR targets. The number above each bar indicates the factor by which total transaction latency differs from that of the no-CPR control. }
  \label{fig:breakdown}
\end{figure*}

\autoref{fig:theta-throughput} shows that most throughput curves are stable under all contention levels, with only two exceptions.
\autoref{fig:theta-throughput-a} shows that a high CPR fraction $f$ significantly degrades throughput.
Furthermore, \autoref{fig:theta-throughput-b} shows that a high average fan-out ($\mu = 4$) reduces the throughput at a higher contention ($\theta \geq 0.8$).
We can see in \autoref{fig:theta-throughput-c} that the three lines for the maximum CPRs per property coincide; there is no noticeable effect from varying this parameter.
\autoref{fig:theta-throughput-d} shows the same; there is no noticeable effect from increased contention when varying the concentration $\alpha$.

\subsection{Contention Breakdown}
\label{sec:contention-breakdown}
To provide insight into throughput fluctuations across different configurations, our system provides a breakdown of the fraction of transaction time spent in various parts of the system. These measurements are grouped into five categories:
\begin{enumerate}

\item \textbf{Useful work}: time the transaction's own operations spend executing on a processor (the successful attempt only; excludes cascade work). 
\item \textbf{Abort backoff}: time a transaction spends waiting to be restarted after its group aborted by the cautious waiting protocol. 
\item \textbf{Waiting for cascade:} time after the transaction's own operations finish, waiting for its CPR-triggered cascade to complete before the group commits.
\item \textbf{Lock wait (admission)}: time blocked before starting, because not all required locks are available (preclaim); includes the pacing delay between admission attempts.
\item \textbf{Admitted, not in service:} time an admitted transaction waits for a free processor. This also includes the wasted work and rollback costs.
    
\end{enumerate}

\paragraph{Low Contention} The results in \autoref{fig:breakdown-a} shows the breakdown under low contention. 
The no-CPR control spends around 15\% of its time on useful work, a tiny fraction on commit, and 80\% on waiting for a processor to become available.
This is expected; the no-CPR baseline is configured to be capacity-bound.
Increasing the CPR fraction $f$ to 0.05 introduces two new categories of time spent: waiting for CUs and lock waits.
The fraction of time spent in these categories grows with $f$, the probability of triggering a CPR.
At a high CPR fraction ($f = 0.8$), the fraction of time spent waiting for CUs exceeds 40\%.
Furthermore, at this CPR fraction, a transaction spends around 25\% of the time in abort backoff, resulting in almost no useful work being done.
This results in needing 17 times as much time per transaction.
For concentrated and spread CPR targets, the amount of useful work remains more or less the same as that of the no-CPR control (1.3x for concentrated, $\alpha=0.05$, and for spread, $\alpha=100$). 
This matches the earlier throughput experiment, in which throughput remained largely unaffected across all concentrations.

\paragraph{Medium Contention} In \autoref{fig:breakdown-b}, we see that with medium contention, the fraction of time spent in different parts of the system of the no-CPR baseline remains largely stable.
The useful work percentage remains unchanged (since the baseline configuration was selected for this property), and only a small fraction of lock wait is introduced due to contention.
However, at high CPR fractions, abort backoff costs start to dominate.
At high $f$, the system triggers many more CPRs, and due to the medium contention, transactions are more likely to affect the same instances across models.
Therefore, the triggered CPRs are more likely to conflict with other transactions.
The result is that around 75\% of the time is spent in abort backoff, and a transaction takes, on average, 20 times longer than the no-CPR baseline.
For concentrated ($\alpha = 0.05$) and spread ($\alpha = 100$) CPR targets, we see that around 30\% of the time is spent waiting for cascades. 
However, this does not result in a large decrease in throughput.

\paragraph{High Contention} \autoref{fig:breakdown-c} shows the effects of increasing the contention further. 
Even for the no-CPR control, the system spends around 15\% of its time waiting for locks. 
However, still no effect on the throughput, since the system remains capacity-bound.
Introducing CPRs into the system exacerbates this effect: under high contention, CPRs are more likely to affect the same instances as transactions.
This increases the probability of conflict, thereby increasing lock wait times, since transactions cannot preclaim all the locks they need. 
With a CPR fraction of only $f = 0.05$, this results in spending almost 20\% of the total runtime waiting for locks.
At higher CPR fractions, the fraction of time spent in abort backoff instead dominates. 
For a CPR fraction $f = 0.8$, transactions spend 95\% of their time in abort backoff, indicating that CUs being unable to acquire their locks is the main source of conflict.
At the same time, the fraction of useful work done is very low; a transaction takes, on average, 45 times longer to execute than one in the no-CPR baseline.
For the concentration, we also observe a large fraction of time being spent in abort backoff.
At higher concentration ($\alpha = 0.05$), most of the time is spent here.
High contention increases the probability that two transactions affect the same instance; concentration increases the probability that two CPRs target the same resource within an instance.
Since multiple high-contention configurations spent most of their time in abort backoff, we investigate how varying the backoff delay affects their throughput to see whether the results are artifacts of parameter selection.

\begin{figure}[t]
  \centering
  \includegraphics[width=\linewidth]{images/EAnB/wl_axes_legend.pdf}\\[2pt]
  \begin{subfigure}[b]{0.49\linewidth}
    \includegraphics[width=\linewidth, trim=0 8pt 0 0, clip]{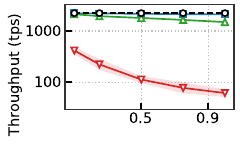}
    \caption{CPR fraction $f$. \\ low=0.05; mid=0.25; high=0.80}
    \label{fig:update-fraction-a}
  \end{subfigure}\hfill
  \begin{subfigure}[b]{0.49\linewidth}
    \includegraphics[width=\linewidth, trim=0 8pt 0 0, clip]{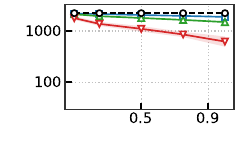}
    \caption{CPR fan-out $\mu$. \\ low=1; mid=2; high=4}
    \label{fig:update-fraction-b}
  \end{subfigure}

  \begin{subfigure}[b]{0.49\linewidth}
    \includegraphics[width=\linewidth]{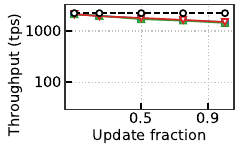}
    \caption{Max. outgoing CPR $m$.\\ low=2; mid=3; high=5}
    \label{fig:update-fraction-c}
  \end{subfigure}\hfill
  \begin{subfigure}[b]{0.49\linewidth}
    \includegraphics[width=\linewidth]{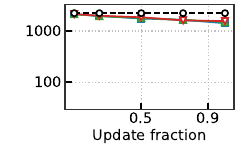}
    \caption{CPR concentration $\alpha$. \\ low=100; mid=1.0; high=0.05}
    \label{fig:update-fraction-d}
  \end{subfigure}
  \caption{Throughput versus update-transaction fraction. Lines show the mean over 5 runs; shaded bands show the min--max range. }
  \label{fig:update-fraction}
\end{figure}

\subsubsection{Backoff delay}
\label{sssec:backoff-delay}

\begin{table}[t]
  \centering
  \caption{Sensitivity to the abort backoff delay at $\theta = 0.8$ (10 seeds, throughput as geometric mean). Aborts are per completed transaction.}
  \label{tab:backoff-delay}
  \small
  \setlength{\tabcolsep}{4pt}
  \begin{tabular}{
      S[table-format=3.0]
      S[table-format=4.1] S[table-format=1.2] S[table-format=1.2]
      @{\hspace{12pt}}
      S[table-format=2.1] S[table-format=1.2] S[table-format=1.2]}
    \toprule
    & \multicolumn{3}{c}{$\alpha = 0.05$}
    & \multicolumn{3}{c}{$f = 0.80$} \\
    \cmidrule(lr){2-4} \cmidrule(lr){5-7}
    {Delay (ms)} & {tps} & {Aborts} & {Backoff}
                 & {tps} & {Aborts} & {Backoff} \\
    \midrule
      9 & 1480.8 & 0.11 & 0.63 & 28.3 & 3.56 & 0.89 \\
     90 & 1648.1 & 0.05 & 0.67 & 49.6 & 1.00 & 0.95 \\
    180 & 1665.9 & 0.04 & 0.68 & 51.4 & 0.81 & 0.95 \\
    \bottomrule
  \end{tabular}
\end{table}
We performed a sensitivity analysis of the exponential backoff delay, varying it to 9ms, 90 ms, and 180 ms.
\autoref{tab:backoff-delay} shows that the fraction of time spent in backoff does not change much as the delay is varied.
For high concentration ($\alpha = 0.05$), the fraction of time spent in backoff increases from 0.63 to 0.68 as the delay increases from 9 ms to 180 ms.
Similarly, for a high CPR fraction $f$, the backoff time fraction increases from 0.89 to 0.95 as the delay increases from 9 to 180 ms.
Furthermore, although increasing the delay increases the throughput, it has only a small effect on the time spent in backoff.

\subsection{Update Fraction}
\label{sec:update-fraction}
Another factor affecting performance is the number of transactions that perform writes. 
More writes increase the contention. 
Furthermore, more writes also trigger more CPRs, which also contend for resources.
For this experiment, we generate transactions and vary the fraction of update transactions.
Each transaction executes 10 operations under medium contention ($\theta=0.5$).
The update transactions consist of 5 read and 5 write operations.
We set the number of cores to 24 for this experiment.

\begin{figure}[t!]
  \centering
  \includegraphics[width=\linewidth]{images/EAnB/wl_axes_legend.pdf}\\[2pt]
  \begin{subfigure}[b]{0.49\linewidth}
    \includegraphics[width=\linewidth, trim=0 8pt 0 0, clip]{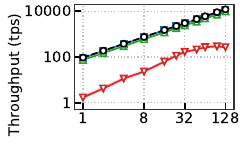}
    \caption{CPR fraction $f$.\\ low=0.05; mid=0.25; high=0.80}
    \label{fig:cores-a}
  \end{subfigure}\hfill
  \begin{subfigure}[b]{0.49\linewidth}
    \includegraphics[width=\linewidth, trim=0 8pt 0 0, clip]{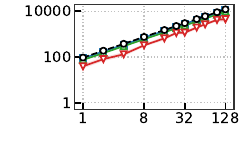}
    \caption{CPR fan-out. $\mu$.\\ low=1; mid=2; high=4}
    \label{fig:cores-b}
  \end{subfigure}

  \begin{subfigure}[b]{0.49\linewidth}
    \includegraphics[width=\linewidth]{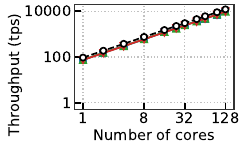}
    \caption{Max. outgoing CPR $m$.\\ low=2; mid=3; high=5}
    \label{fig:cores-c}
  \end{subfigure}\hfill
  \begin{subfigure}[b]{0.49\linewidth}
    \includegraphics[width=\linewidth]{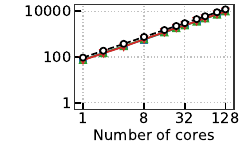}
    \caption{CPR concentration $\alpha$.\\ low=100; mid=1.0; high=0.05}
    \label{fig:cores-d}
  \end{subfigure}
  \caption{Throughput versus core count. Lines show the mean over 5 seeds; shaded bands show
    the min--max range. }
  \label{fig:cores}
\end{figure}

\autoref{fig:update-fraction} shows that the throughput of all configurations decreases as the update fraction increases.
These effects are particularly pronounced at high CPR fraction $f$, where increasing $ f$ sharply increases system load by triggering many more CPRs. 
A similar, albeit smaller, effect is observed for a high fan-out $\mu$; throughput degrades sharply as the fraction of update transactions increases.
This is due to the larger number of CPRs being triggered.
Since each write has a probability $f$ of triggering $\mu$ CPRs, the expected number of CPRs per write is $f \cdot \mu$.
Increasing the average number of triggered CPRs $\mu$ and the number of writes simultaneously increases contention and decreases performance.
Neither the maximum number of outgoing CPRs $m$ nor the CPR concentration $\alpha$ affect the throughput in this scenario.

\subsection{Scalability}
\label{sec:scalability}
The previous three experiments investigated the impact of different CPR configurations under a fixed number of cores. In this section, we vary the number of cores to evaluate how CPRs scale with the number of cores. Each transaction accesses 10 resources with medium contention ($\theta = 0.5$). 

\autoref{fig:cores-a} shows that throughput scales close to linearly with the number of cores under the no-CPR control and the low and medium CPR fractions.
For a high CPR fraction ($f = 0.80$), the throughput is significantly worse than for all other configurations; however, up to 64 cores, it follows the same throughput-scaling pattern as the number of cores increases.
For higher core counts, the throughput curve appears to flatten.
\autoref{fig:cores-b} shows that increasing the fan-out $\mu$ to 4 slightly reduces throughput, although throughput still scales normally with the number of cores.
For $\mu = 1$ and $\mu = 2$, the throughput curve deviates little from the no-CPR baseline, indicating that the CPR-induced workload is manageable for the system.
\autoref{fig:cores-c} shows that increasing the maximum number of outgoing CPRs, $m$, does not affect throughput, since all lines coincide.

\autoref{fig:cores-d} shows a similar result: at all concentration levels, the throughput closely matches that of the no-CPR baseline.

\subsection{Transaction Length}
\label{sec:transaction-length}
\begin{figure}[t!]
  \centering
  \includegraphics[width=\linewidth]{images/EAnB/wl_axes_legend.pdf}\\[2pt]
  \begin{subfigure}[t]{0.49\linewidth}
    \includegraphics[width=\linewidth, trim=0 8pt 0 0, clip]{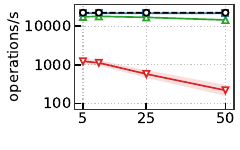}
    \caption{CPR fraction$f$. \\  low=0.05; mid=0.25; high=0.80}
    \label{fig:txnlen-a}
  \end{subfigure}\hfill
  \begin{subfigure}[t]{0.49\linewidth}
    \includegraphics[width=\linewidth, trim=0 8pt 0 0, clip]{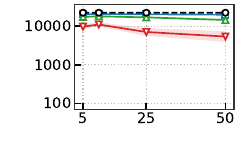}
    \caption{CPR fan-out $\mu$.\\ low=1; mid=2; high=4}
    \label{fig:txnlen-b}
  \end{subfigure}

  \begin{subfigure}[t]{0.49\linewidth}
    \includegraphics[width=\linewidth]{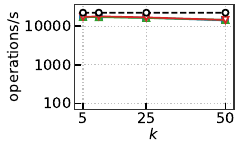}
    \caption{Max. outgoing CPR $m$.\\ low= 2; mid=3; high=5}
    \label{fig:txnlen-c}
  \end{subfigure}\hfill
  \begin{subfigure}[t]{0.49\linewidth}
    \includegraphics[width=\linewidth]{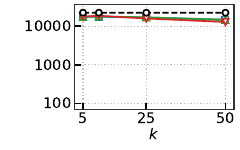}
    \caption{CPR concentration $\alpha$. \\ low=100; mid=1.0; high=0.05}
    \label{fig:txnlen-d}
  \end{subfigure}
  \caption{Influence of transaction length on throughput (in operations per second).}
  \label{fig:txnlen}
\end{figure}

Another factor that impacts performance is the number of resources accessed by a transaction. 
As transaction lengths increase, concurrent accesses by different transactions becomes more likely.
Additionally, as the number of write operations increases, transactions potentially trigger more \acp{CPR}.
In this experiment, we vary the number of resources affected by a single transaction. 
Since shorter transactions typically yield higher throughput than longer transactions, we measure the throughput in operations per second instead.
We use medium contention ($\theta = 0.5$), 24 cores, and fix the fraction of update transactions to 0.5.

\autoref{fig:txnlen} shows that throughput is largely unaffected by increasing the transaction length. 
\autoref{fig:txnlen-a} shows the exception in the high-CPR-fraction configuration. 
We see that increasing the transaction length reduces throughput by around three-fold when increasing it from 5 to 50 operations. 

\autoref{fig:txnlen-b} shows that increasing fan-out $\mu$ reduces throughput.
When increasing transaction length $k$, the throughput is reduced more for larger $\mu$, i.e., there is an interaction.
\autoref{fig:txnlen-c} again shows no impact of varying maximum $m$, as all lines coincide.
\autoref{fig:txnlen-d} shows that the throughput decreases similarly regardless of CPR target concentration.

\subsection{CC and Waiting Protocol}

Previous experiments have shown that with a high CPR fraction $f$ most of the time is spent in abort backoff (around 95\%).
In this experiment, we examine whether we can attribute the time spent on aborts to the selected concurrency control (CC) and waiting protocol.
To this end, we run the same configuration using a concurrency protocol without deadlocks (C2PL), which therefore has no aborts, and we run it under SS2PL with different waiting protocols.

\begin{figure}[t!]
  \centering
  \includegraphics[width=\linewidth]{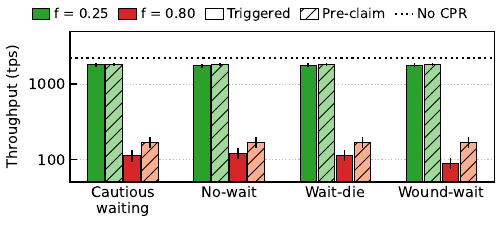}
  \caption{Throughput under the four waiting policies.}
  \label{fig:cc-throughput}
\end{figure}

\autoref{fig:cc-throughput} shows that for a CPR fraction $f$ of 25\%, pre-claiming all locks required by the transaction and its triggered CPRs performs slightly better than claiming the locks as needed for the CPRs. 
Furthermore, the green bars for the various waiting protocols have similar throughput, with cautious waiting having the best at 1805 and no-wait the worst at 1751.

The ordering changes for a CPR fraction $f$ of 80\%.
The best throughput is achieved with no-wait at 119, and the worst with wound-wait at 88. 
No-wait is likely to have the best throughput under this configuration because it minimizes lock hold time by immediately aborting transactions rather than allowing them to block.
As wound-wait blocks the lock holder rather than the requester, this protocol incurs the most overhead, which is especially pronounced under cascading CPRs.
As pre-claiming cannot induce deadlocks, all the pre-claim bars across all waiting protocols coincide.
All in all, the results do not suggest that the high abort costs are attributable to the selected waiting protocol.

\subsection{Heterogeneous Data Models}
\begin{figure}[t!]
  \centering
  \includegraphics[width=\linewidth]{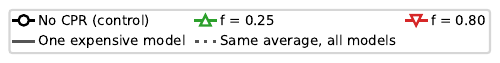}\\[2pt]
  \begin{subfigure}[t]{0.49\linewidth}
    \includegraphics[width=\linewidth]{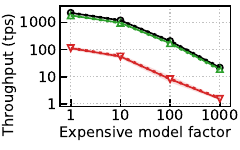}
    \caption{$\theta = 0.5$}
    \label{fig:mcpu2-a}
  \end{subfigure}\hfill
  \begin{subfigure}[t]{0.49\linewidth}
    \includegraphics[width=\linewidth]{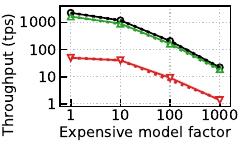}
    \caption{$\theta = 0.8$}
    \label{fig:mcpu2-b}
  \end{subfigure}
 \caption{Impact of having one model with very long operation times vs. each model having the average of the model costs, under two contention levels (medium=0.5 and high=0.8).}
  \label{fig:mcpu2}
\end{figure}
The previous experiments assumed that, while the schemas varied, the operation time for each model was identical. 
This is the same as having a single data model, replicated multiple times.
In this experiment, we increase the operation time for a single model to multiples of the default operation cost (10x, 100x, 1000x).
We compare the throughput of this configuration against one where each model costs equal to the average of all models in this configuration.
The goal of this experiment is to measure the performance impact of this change.

\autoref{fig:mcpu2-a} shows the throughput change under medium contention ($\theta = 0.5$) when increasing the expensive models cost.
The solid line represents the case with a single expensive model, and the dotted line is the same configuration, except that each model costs the average of the expensive model and the other models.
In all cases, throughput decreases as the cost of the expensive model increases; this is expected, as it implies more work.
However, in all cases, the solid and dotted lines coincide; this indicates that it makes no difference whether we have one expensive model or the same cost spread uniformly across all the models.

\autoref{fig:mcpu2-b} shows the same experiment under high contention ($\theta = 0.8$). 
This experiment again shows the same pattern; it does not matter whether we have one expensive model or if the cost is spread evenly across all models.

\subsection{Parameter Interactions}
\label{sec:parameter-interactions}

In the previous experiments, we looked at the effects of the four CPR graph parameters on throughput in isolation. 
However, there might also be interaction effects arising from the combinations of these parameters.
To this end, we measure the pairwise interactions between the contention parameter $\theta$ and the CPR graph parameters: the CPR fraction $f$, the average number of triggered CPRs (fan-out) $\mu$, and the CPR target concentration $\alpha$.
Since the maximum number of triggered CPRs, $m$, did not affect throughput in any of the experiments, it is excluded from this analysis.

\begin{figure}[t]
    \centering
    \begin{subfigure}[t]{0.49\linewidth}
        \includegraphics[width=\linewidth]{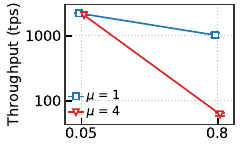}
        \vspace{-10pt}
        \caption{Interaction between $f$ and $\mu$}
        \label{fig:fxmu}
    \end{subfigure}\hfill
    \begin{subfigure}[t]{0.49\linewidth}
        \includegraphics[width=\linewidth]{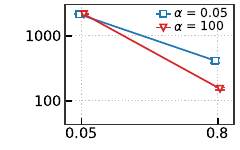}
        \caption{Interaction between $f$ and $\alpha$}
        \label{fig:fxalpha}
    \end{subfigure}

    \begin{subfigure}[t]{0.49\linewidth}
        \includegraphics[width=\linewidth]{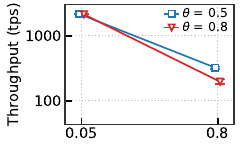}
        \caption{Interaction between $f$ and $\theta$}
        \label{fig:fxtheta}
    \end{subfigure}\hfill
    \begin{subfigure}[t]{0.49\linewidth}
        \includegraphics[width=\linewidth]{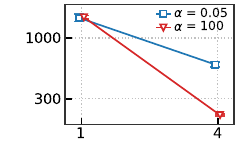}
        \caption{Interaction between $\mu$ and $\alpha$}
        \label{fig:muxalpha}
    \end{subfigure}

    \begin{subfigure}[t]{0.49\linewidth}
        \includegraphics[width=\linewidth]{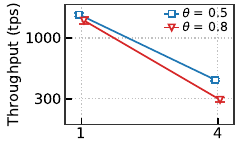}
        \vspace{-10pt}
        \caption{Interaction between  $\mu$ and $\theta$}
        \label{fig:muxtheta}
    \end{subfigure}\hfill
    \begin{subfigure}[t]{0.49\linewidth}
        \includegraphics[width=\linewidth]{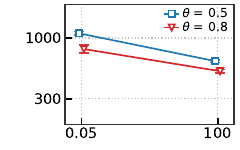}
        \caption{Interaction between  $\alpha$ and $\theta$}
        \label{fig:alphaxtheta}
    \end{subfigure}
    \caption{Pairwise interactions between the CPR graph parameters and contention.}
    \label{fig:factorial}
\end{figure}

\begin{figure}[t!]
  \centering
  \includegraphics[width=\linewidth]{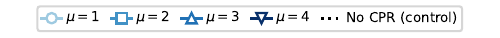}\\[2pt]
  \begin{subfigure}[t]{0.49\linewidth}
    \includegraphics[width=\linewidth]{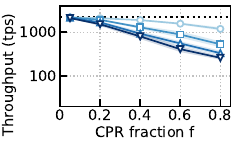}
    \caption{Concentrated ($\alpha = 0.05$)}
    \label{fig:fmu-a}
  \end{subfigure}\hfill
  \begin{subfigure}[t]{0.49\linewidth}
    \includegraphics[width=\linewidth]{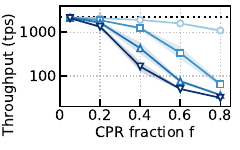}
    \caption{Spread ($\alpha = 100$)}
    \label{fig:fmu-b}
  \end{subfigure}
  \caption{Three-way interaction of $f$, $\mu$ and $\alpha$
    ($\theta = 0.5$, 10 seeds, geometric mean with 95\,\% confidence band).}
  \label{fig:fmu}
\end{figure}

\paragraph{Pairwise Interactions}
\autoref{fig:fxmu} shows the interaction between the CPR fraction $f$ and the average number of triggered CPRs $\mu$.
The lines diverge, which indicates an interaction that exacerbates the individual effects.
\autoref{fig:fxalpha} shows the interaction between the CPR fraction $f$ and the CPR target concentration $\alpha$. 
The lines diverge, indicating an interaction effect.
\autoref{fig:fxtheta} shows how the CPR fraction $f$ and the contention $\theta$ interact.
Since the lines are almost parallel, there is no interaction effect.

\autoref{fig:muxalpha} shows the interaction between the average number of triggered CPRs $\mu$ and the CPR target concentration $\alpha$.
Since the two lines are diverging, increasing both the average number of triggered CPRs and the CPR target concentration reduces throughput more than increasing either parameter alone.
\autoref{fig:muxtheta} shows the interaction between the average number of triggered CPRs $\mu$ and contention $\theta$.
The lines are parallel, indicating there is no interaction effect.
\autoref{fig:alphaxtheta} shows how the CPR target concentration $\alpha$ interacts with the contention $\theta$.
The lines are almost parallel, indicating the absence of an interaction effect.

\paragraph{Three-way Interactions}
\autoref{fig:fmu} shows the three-way interactions between the CPR fraction $f$, the average number of triggered CPRs $\mu$, and the CPR target concentration $\alpha$. 

\autoref{fig:fmu-a} shows that for concentrated CPR targets, there is no strong interaction effect. 
Even for high CPR fraction $f$ and a high $\mu$, the throughput reduction is limited.
On the other hand, \autoref{fig:fmu-b} shows a large interaction effect for the values where $f \times \mu \geq 1$. 
This is expected, as it means that each CU will trigger at least one other CU; i.e., we can expect cascades.

This suggests that having many CPRs (a high CPR fraction and a high average number of CPRs triggered) spread across a wide range of targets strongly reduces throughput. 
This is supported by the fact that at $f \times \mu \geq 1$, for spread CPR targets, the cascades trigger 4-8x more CUs than for the concentrated CPR targets.

\section{Discussion}
\label{sec:discussion}

Our analyses and experiments of a simulated consistency-aware multi-model system produced five findings.

First, we found that a high CPR fraction ($f = 0.8$) decreased throughput the most across all contention levels, because it requires many distinct locks.
The number of locks requested concurrently affects throughput more than the number of transactions that try to acquire a lock on the same resource.
Increasing contention $\theta$ only exacerbates the effects of requiring many distinct locks, because now the same locks fall onto a smaller set of resources.
This can be attributed to the CPR fraction, which reflects the probability that a CPR is triggered. 
Having a high probability of dynamically generated work increases the probability of conflicts and, therefore, of aborts.
This is also evident in the scalability breakdown, where the abort backoff delay dominates in configurations with a high CPR fraction.
Due to the aborts, the average latency of a single transaction is 45x that of a transaction in the no-CPR baseline.
This finding is consistent with classic 2PL models~\cite{tay1985locking}.

Second, a high CPR fraction $f$ and a high average number of triggered CPRs $\mu$ typically decrease throughput significantly, due to large cascades.
However, at high CPR target concentrations, cascade size is limited; therefore, throughput is less affected.

Third, the transaction length does not significantly impact throughput in operations per second, except at a high CPR fraction ($f = 0.8$), where the throughput drops sharply. 
This is partially expected because larger transactions have more writes, which lead to more CPRs.
However, the same drop is not observed when the other parameters are increased.
The explanation is that only at $f = 0.8$ does the system experience thrashing.

Fourth, the selected concurrency control and waiting protocols did not significantly impact performance. 

Fifth, introducing heterogeneity in operation time per model did not introduce new effects; the effects were identical to the effects that would have been induced by spreading the same operation time equally across all models.

\section{Related Work}
\label{sec:related_work}
\paragraph
{Single-model databases}
Several performance analyses use simulation to study concurrent ACID transactions in centralized, single-model database systems.
Ries et al.~\cite{10.1145/320071.320078} analyze the performance impact of different locking strategies in a single-processor setting.
Agrawal et al.~\cite{131508}, Dandamudi et al.~\cite{dandamudi1991locking}, and Jumah et al.~\cite{al-jumahImplementationModelingTwophase2000} extend this line of work to multi-processor systems.
While these works analyze concurrency, they remain restricted to single-model settings and do not model automatic consistency-preserving updates.

\paragraph{Multidatabases}
Another body of work considers heterogeneous and multidatabase systems.
Breitbart et al.~\cite{128323} evaluate the performance of distributed multidatabases composed of autonomous, heterogeneous databases.
Segun et al.~\cite{10.1007/3-540-44743-1_11} extend DBsim~\cite{DLPB:conf/adbis/NorvaagSB97} to support concurrency testing in multidatabase systems.
These works support multi-model settings but treat individual databases as independent without automatic cross-model consistency preservation.

\paragraph{Heterogeneous Data Models}
Several approaches have been proposed to maintain consistency across related models, including
Triple Graph Grammars (TGGs)~\cite{10.1145/3426425.3426932}, which use bidirectional updates to synchronize two models.
Other works consider concurrent model synchronization, in which the source and target can be updated simultaneously~\cite{10.1007/978-3-642-28872-2_13}.
However, this notion of concurrency differs from the database concept:
It is typically aimed only at handling concurrent updates between pairs of models~\cite{orejas2013propagation}, rather than updates between an arbitrary number of models.

Federated databases are another example of a system that allows multiple, different, autonomous
data models to co-exist, together with \textit{partial} automatic consistency preservation across
schema layers.
Yet, such automatic preservation is typically defined only for a subset of operations~\cite{li2001updatability} and does not directly address concurrent multi-model updates with automatic consistency preservation.

Finally, multi-model databases support multiple data models inside a single system. 
Existing works on multi-model databases focus on evolution management~\cite{HOLUBOVA2021101932}, assume copies of data in the same schema across different data models~\cite{10.1007/978-3-030-14177-6_2}, or do not support multi-model transactions~\cite{10.1145/3323214}.

\paragraph{Multi-Model Systems}
There are existing multi-model systems that support consistency-preserving updates but restrict their execution to sequential updates~\cite{beugnard10YearsModel2024, klare2021enabling}, therefore, we cannot use them to analyze concurrent execution.
Furthermore, we presented an earlier version of \approach~\cite{10.14778/3750601.3750680} for multi-model environments to analyze the throughput impact of consistency-preserving transactions; 
However, in this version, we simplified the consistency-preservation step by probabilistically generating up to $n$ CPRs per transaction.
As a result, it was not possible to analyze the performance impact of a stable CPR structure because the CPR target selection, cascade size, and cascade shape were random.

\smallskip
Overall, prior work does not analyze the performance implications of automatic consistency-preserving updates under concurrent execution in multi-model systems, because automatic consistency preservation is either not modeled or not modeled concurrently.
In summary, we introduce a performance analysis of automatic consistency preservation using our simulator \approach.

\section{Conclusion and Future Work}
\label{sec:conclusion}
This paper examined the performance impact of automatic consistency preservation in multi-model systems.
We implemented a consistency-preservation rule graph generator and parameterized its generation using the fraction of resources with CPRs, the average and maximum outgoing CPR degree, and the in-degree spread.
We used this graph in our simulator \approach to analyze the impact of triggering these consistency-preservation rules on the performance.

Our results show that a high probability of triggering a CPR reduces the throughput the most.  
A parameter interaction study has shown that, when combined with a high average number of triggered CPRs, throughput is reduced even more sharply. 
Furthermore, when the CPR target concentration is increased in this scenario, throughput increases again because a higher concentration limits the size of CPR cascades.
Since under high CPR workloads, smaller transactions scale better, future work could investigate transaction chopping for transactions with CPRs.
Alternatively, since the choice of concurrency protocol did not significantly impact performance, BASE-like execution semantics could be considered to improve throughput at the cost of guaranteed consistency.

\paragraph{Declaration on Generative AI}
In preparing this work, the authors used Grammarly and GPT-5 to assist with spelling and grammar correction as well as bug fixing. The authors reviewed and edited all content and take full responsibility for the final manuscript.

\bibliographystyle{elsarticle-num}
\bibliography{references}

@inproceedings{dandamudi1991locking,
  title={Locking granularity in multiprocessor database systems},
  author={Dandamudi, S and Au, S-L},
  booktitle={Proceedings of the Seventh International Conference on Data Engineering},
  pages={268--269},
  year={1991},
  publisher={IEEE}
}

@inproceedings{beugnard10YearsModel2024,
  title = {10 Years of {{Model Federation}} with {{Openflexo}}: {{Challenges}} and {{Lessons Learned}}},
  shorttitle = {10 Years of {{Model Federation}} with {{Openflexo}}},
  booktitle = {Proceedings of the {{ACM}}/{{IEEE}} 27th {{International Conference}} on {{Model Driven Engineering Languages}} and {{Systems}}},
  author = {Beugnard, Antoine and Champeau, Jo{\"e}l and Dagnat, Fabien and Gu{\'e}rin, Sylvain and Mart{\'i}nez, Salvador},
  year = 2024,
  month = sep,
  pages = {25--36},
  publisher = {ACM},
  address = {Linz Austria},
  doi = {10.1145/3640310.3674084},
  urldate = {2025-09-29},
  isbn = {979-8-4007-0504-5},
  langid = {english}
}

@article{klare2021enabling,
  title={Enabling consistency in view-based system development—the vitruvius approach},
  author={Klare, Heiko and Kramer, Max E and Langhammer, Michael and Werle, Dominik and Burger, Erik and Reussner, Ralf},
  journal={Journal of Systems and Software},
  volume={171},
  pages={110815},
  year={2021},
  publisher={Elsevier}
}

@inproceedings{li2001updatability,
  title={Updatability in federated database systems},
  author={Li Lee, Mong and Yeung Lee, Sin and Wang Ling, Tok},
booktitle={Proceedings of the 12th International Conference on Database and Expert Systems Applications},
  pages={2--11},
  year={2001},
  organization={Springer}
}

@article{2pl,
  title={The notions of consistency and predicate locks in a database system},
  author={Eswaran, Kapali P and Gray, Jim N and Lorie, Raymond A and Traiger, Irving L},
  journal={Communications of the ACM},
  volume={19},
  number={11},
  pages={624--633},
  year={1976},
  publisher={ACM}
}

@INPROCEEDINGS{131508,
  author={Agrawal, D. and El Abbadi, A. and Lang, A.E.},
  booktitle={[1991] Proceedings. Seventh International Conference on Data Engineering}, 
  title={Performance characteristics of protocols with ordered shared locks}, 
  year={1991},
  volume={},
  number={},
  pages={592-601},
  doi={10.1109/ICDE.1991.131508}}

@book{bernstein1987concurrency,
  title={Concurrency control and recovery in database systems},
  author={Bernstein, Philip A and Hadzilacos, Vassos and Goodman, Nathan and others},
  volume={370},
  year={1987},
  publisher={Addison-wesley Reading}
}

@book{weikum2001transactional,
  title={Transactional information systems: theory, algorithms, and the practice of concurrency control and recovery},
  author={Weikum, Gerhard and Vossen, Gottfried},
  year={2001},
  publisher={Elsevier}
}

@article{orejas2013propagation,
  author       = {Fernando Orejas and
                  Artur Boronat and
                  Hartmut Ehrig and
                  Frank Hermann and
                  Hanna Sch{\"{o}}lzel},
  title        = {On Propagation-Based Concurrent Model Synchronization},
  journal      = {Electron. Commun. Eur. Assoc. Softw. Sci. Technol.},
  volume       = {57},
  year         = {2013},
  url          = {https://doi.org/10.14279/tuj.eceasst.57.871},
  doi          = {10.14279/TUJ.ECEASST.57.871},
  bibsource    = {dblp computer science bibliography, https://dblp.org}
}

@inproceedings{10.1145/3426425.3426932,
author = {Weidmann, Nils and Fritsche, Lars and Anjorin, Anthony},
title = {A search-based and fault-tolerant approach to concurrent model synchronisation},
year = {2020},
isbn = {9781450381765},
publisher = {Association for Computing Machinery},
address = {New York, NY, USA},
url = {https://doi.org/10.1145/3426425.3426932},
doi = {10.1145/3426425.3426932},
booktitle = {Proceedings of the 13th ACM SIGPLAN International Conference on Software Language Engineering},
pages = {56–71},
numpages = {16},
location = {Virtual, USA},
series = {SLE 2020}
}

@InProceedings{10.1007/978-3-642-28872-2_13,
author="Hermann, Frank
and Ehrig, Hartmut
and Ermel, Claudia
and Orejas, Fernando",
editor="de Lara, Juan
and Zisman, Andrea",
title="Concurrent Model Synchronization with Conflict Resolution Based on Triple Graph Grammars",
booktitle="Fundamental Approaches to Software Engineering",
year="2012",
publisher="Springer Berlin Heidelberg",
address="Berlin, Heidelberg",
pages="178--193",
isbn="978-3-642-28872-2",
doi = {10.1007/978-3-642-28872-2_13}
}

@INPROCEEDINGS{128323,
  author={Breitbart, Y. and Morales, H. and Silberschatz, A. and Thompson, G.},
  booktitle={Proceedings of the 5th Jerusalem Conference on Information Technology, 1990. 'Next Decade in Information Technology'}, 
  title={Multidatabase performance evaluation}, 
  year={1990},
  volume={},
  number={},
  pages={507-519},
  doi={10.1109/JCIT.1990.128323}}

@inproceedings{10.1007/3-540-44743-1_11,
  title = {A Transaction Processing Model for the Mobile Data Access System},
  booktitle = {Parallel Computing Technologies},
  author = {Segun, K. and Hurson, A. R. and Spink, A.},
  editor = {Malyshkin, Victor},
  year = 2001,
  pages = {112--127},
  publisher = {Springer Berlin Heidelberg},
  address = {Berlin, Heidelberg},
  isbn = {978-3-540-44743-6},
  doi = {10.1023/A:1011646626868},
  url = {https://link.springer.com/article/10.1023/A:1011646626868}
}

@inproceedings{DLPB:conf/adbis/NorvaagSB97,
  author    = {Kjetil N{\o}rv{\aa}g and
               Olav Sandst{\aa} and
               Kjell Bratbergsengen},
  title     = {Concurrency Control in Distributed Object-Oriented Database Systems},
  booktitle = {Proceedings of the First East-European Symposium on Advances
               in Databases and Information Systems (ADBIS'97), St.-Petersburg,
               September 2-5, 1997. Volume 1: Regular Papers},
  publisher = {Nevsky Dialect},
  year      = {1997},
  pages     = {9-17},
  ee        = {db/conf/adbis/NorvaagSB97.html},
  bibsource = {DBLP, http://dblp.uni-trier.de}
}

@article{10.1145/320071.320078,
author = {Ries, Daniel R. and Stonebraker, Michael R.},
title = {Locking granularity revisited},
year = {1979},
issue_date = {June 1979},
publisher = {Association for Computing Machinery},
address = {New York, NY, USA},
volume = {4},
number = {2},
issn = {0362-5915},
url = {https://doi.org/10.1145/320071.320078},
doi = {10.1145/320071.320078},
journal = {ACM Trans. Database Syst.},
month = jun,
pages = {210–227},
numpages = {18}
}

@article{al-jumahImplementationModelingTwophase2000,
  title = {Implementation and Modeling of Two-Phase Locking Concurrency Control---a Performance Study},
  author = {{Al-Jumah}, N.B and Hassanein, H.S and {El-Sharkawi}, M},
  year = 2000,
  month = mar,
  journal = {Information and Software Technology},
  volume = {42},
  number = {4},
  pages = {257--273},
  issn = {09505849},
  doi = {10.1016/S0950-5849(99)00062-2},
  urldate = {2025-09-12},
  copyright = {https://www.elsevier.com/tdm/userlicense/1.0/},
  langid = {english},
}

@article{10.1145/132271.132275,
author = {Hsu, Meichun and Zhang, Bin},
title = {Performance evaluation of cautious waiting},
year = {1992},
issue_date = {Sept. 1992},
publisher = {Association for Computing Machinery},
address = {New York, NY, USA},
volume = {17},
number = {3},
issn = {0362-5915},
url = {https://doi.org/10.1145/132271.132275},
doi = {10.1145/132271.132275},
journal = {ACM Trans. Database Syst.},
month = sep,
pages = {477–512},
numpages = {36}
}

@article{10.14778/3750601.3750680,
author = {Zacouris, Zenon and Acosta, Maribel},
title = {Simulating a Transactional Server for Multi-Model Systems},
year = {2025},
issue_date = {August 2025},
publisher = {VLDB Endowment},
volume = {18},
number = {12},
issn = {2150-8097},
url = {https://doi.org/10.14778/3750601.3750680},
doi = {10.14778/3750601.3750680},
journal = {Proc. VLDB Endow.},
month = aug,
pages = {5395–5398},
numpages = {4}
}

@article{10.1145/3323214,
author = {Lu, Jiaheng and Holubov\'{a}, Irena},
title = {Multi-model Databases: A New Journey to Handle the Variety of Data},
year = {2019},
issue_date = {May 2020},
publisher = {Association for Computing Machinery},
address = {New York, NY, USA},
volume = {52},
number = {3},
issn = {0360-0300},
url = {https://doi.org/10.1145/3323214},
doi = {10.1145/3323214},
journal = {ACM Comput. Surv.},
month = jun,
articleno = {55},
numpages = {38}
}

@article{HOLUBOVA2021101932,
title = {Evolution management in multi-model databases},
journal = {Data \& Knowledge Engineering},
volume = {136},
pages = {101932},
year = {2021},
issn = {0169-023X},
doi = {https://doi.org/10.1016/j.datak.2021.101932},
url = {https://www.sciencedirect.com/science/article/pii/S0169023X21000598},
author = {Irena Holubová and Michal Vavrek and Stefanie Scherzinger}
}

@InProceedings{10.1007/978-3-030-14177-6_2,
author="Liu, Zhen Hua
and Lu, Jiaheng
and Gawlick, Dieter
and Helskyaho, Heli
and Pogossiants, Gregory
and Wu, Zhe",
editor="Gadepally, Vijay
and Mattson, Timothy
and Stonebraker, Michael
and Wang, Fusheng
and Luo, Gang
and Teodoro, George",
title="Multi-model Database Management Systems - A Look Forward",
booktitle="Heterogeneous Data Management, Polystores, and Analytics for Healthcare",
year="2019",
publisher="Springer International Publishing",
address="Cham",
pages="16--29",
isbn="978-3-030-14177-6"
}

@incollection{DAYAL1988150,
title = {ACTIVE DATABASE MANAGEMENT SYSTEMS},
editor = {C. BEERI and J.W. SCHMIDT and U. DAYAL},
booktitle = {Proceedings of the Third International Conference on Data and Knowledge Bases},
publisher = {Morgan Kaufmann},
pages = {150-169},
year = {1988},
isbn = {978-1-4832-1313-2},
doi = {https://doi.org/10.1016/B978-1-4832-1313-2.50019-6},
url = {https://www.sciencedirect.com/science/article/pii/B9781483213132500196},
author = {Umeshwar Dayal}
}

@article{10.1145/235968.233364,
author = {Colby, Latha S. and Griffin, Timothy and Libkin, Leonid and Mumick, Inderpal Singh and Trickey, Howard},
title = {Algorithms for deferred view maintenance},
year = {1996},
issue_date = {June 1996},
publisher = {Association for Computing Machinery},
address = {New York, NY, USA},
volume = {25},
number = {2},
issn = {0163-5808},
url = {https://doi.org/10.1145/235968.233364},
doi = {10.1145/235968.233364},
journal = {SIGMOD Rec.},
month = jun,
pages = {469–480},
numpages = {12}
}

@incollection{HSU1988171,
title = {AN EXECUTION MODEL FOR ACTIVE DATA BASE MANAGEMENT SYSTEMS},
editor = {C. BEERI and J.W. SCHMIDT and U. DAYAL},
booktitle = {Proceedings of the Third International Conference on Data and Knowledge Bases},
publisher = {Morgan Kaufmann},
pages = {171-179},
year = {1988},
isbn = {978-1-4832-1313-2},
doi = {https://doi.org/10.1016/B978-1-4832-1313-2.50020-2},
url = {https://www.sciencedirect.com/science/article/pii/B9781483213132500202},
author = {Meichun Hsu and Rivka Ladin and Dennis R. McCarthy}
}

@article{raschid1994simulation,
  title={A simulation-based study on the concurrent execution of rules in a database environment},
  author={Raschid, Louiqa and Sellis, Timos and Delis, Alex},
  journal={Journal of Parallel and Distributed computing},
  volume={20},
  number={1},
  pages={20--42},
  year={1994},
  publisher={Elsevier}
}

@article{barabasi1999emergence,
  title={Emergence of scaling in random networks},
  author={Barab{\'a}si, Albert-L{\'a}szl{\'o} and Albert, R{\'e}ka},
  journal={science},
  volume={286},
  number={5439},
  pages={509--512},
  year={1999},
  publisher={American Association for the Advancement of Science}
}

@article{dorogovtsev2000structure,
  title={Structure of growing networks with preferential linking},
  author={Dorogovtsev, Sergey N and Mendes, Jos{\'e} Fernando F and Samukhin, Alexander N},
  journal={Physical review letters},
  volume={85},
  number={21},
  pages={4633},
  year={2000},
  publisher={APS}
}

@incollection{DBLP:books/mc/19/StonebrakerC14,
  author       = {Michael Stonebraker and
                  Ugur {\c{C}}etintemel},
  editor       = {Michael L. Brodie},
  title        = {"One size fits all": an idea whose time has come and gone},
  booktitle    = {Making Databases Work: the Pragmatic Wisdom of Michael Stonebraker},
  series       = {{ACM} Books},
  volume       = {22},
  pages        = {441--462},
  publisher    = {{ACM} / Morgan {\&} Claypool},
  year         = {2019},
  url          = {https://doi.org/10.1145/3226595.3226636},
  doi          = {10.1145/3226595.3226636},
  bibsource    = {dblp computer science bibliography, https://dblp.org}
}

@article{finkelstein1992viewpoints,
  title={Viewpoints: A framework for integrating multiple perspectives in system development},
  author={Finkelstein, Anthony and Kramer, Jeff and Nuseibeh, Bashar and Finkelstein, Ludwik and Goedicke, Michael},
  journal={International Journal of Software Engineering and Knowledge Engineering},
  volume={2},
  number={01},
  pages={31--57},
  year={1992},
  publisher={World Scientific Pub Co Pte Lt}
}

@incollection{spanoudakis2001inconsistency,
  title={Inconsistency management in software engineering: Survey and open research issues},
  author={Spanoudakis, George and Zisman, Andrea},
  booktitle={Handbook of Software Engineering and Knowledge Engineering: Volume I: Fundamentals},
  pages={329--380},
  year={2001},
  publisher={World Scientific}
}

@article{ALBERS2026113037,
title = {Steel does not Sprint (or does it?): Enabling agility for cyber–physical systems through consistency preservation},
journal = {Journal of Systems and Software},
volume = {242},
pages = {113037},
year = {2026},
issn = {0164-1212},
doi = {https://doi.org/10.1016/j.jss.2026.113037},
url = {https://www.sciencedirect.com/science/article/pii/S0164121226002700},
author = {Albert Albers and Anne Koziolek and Thomas Alexander Voelk and Razieh Dehghani and Thomas Weber and Tilman Pfersdorff and Frederik Beck and Maximilian Beck and Katharina Bause and Tobias Düser}
}

@article{cicchetti2019multi,
  title={Multi-view approaches for software and system modelling: a systematic literature review: A. Cicchetti et al.},
  author={Cicchetti, Antonio and Ciccozzi, Federico and Pierantonio, Alfonso},
  journal={Software and Systems Modeling},
  volume={18},
  number={6},
  pages={3207--3233},
  year={2019},
  publisher={Springer}
}

@inproceedings{DBLP:conf/ism2/RabiserZ20,
  author       = {Rick Rabiser and
                  Alois Zoitl},
  editor       = {Francesco Longo and
                  Michael Affenzeller and
                  Antonio Padovano},
  title        = {Towards Mastering Variability in Software-Intensive Cyber-Physical
                  Production Systems},
  booktitle    = {Proceedings of the 2nd International Conference on Industry 4.0 and
                  Smart Manufacturing {(ISM} 2020), Virtual Event, Austria, 23-25 November
                  2020},
  series       = {Procedia Computer Science},
  volume       = {180},
  pages        = {50--59},
  publisher    = {Elsevier},
  year         = {2020},
  url          = {https://doi.org/10.1016/j.procs.2021.01.128},
  doi          = {10.1016/J.PROCS.2021.01.128},
  bibsource    = {dblp computer science bibliography, https://dblp.org}
}

@inproceedings{meier2019single,
  title={Single Underlying Models for Projectional, Multi-View Environments.},
  author={Meier, Johannes and Klare, Heiko and Tunjic, Christian and Atkinson, Colin and Burger, Erik and Reussner, Ralf H and Winter, Andreas},
  booktitle={MODELSWARD},
  pages={117--128},
  year={2019}
}

@article{tay1985locking,
  title={Locking performance in centralized databases},
  author={Tay, Yong Chiang and Goodman, Nathan and Suri, Rajan},
  journal={ACM Transactions on Database Systems (TODS)},
  volume={10},
  number={4},
  pages={415--462},
  year={1985},
  publisher={ACM New York, NY, USA}
}

@inproceedings{ratiu_reactive_2022,
  title = {Reactive Links across Multi-Domain Engineering Models},
  booktitle = {Proceedings of the 25th {{International Conference}} on {{Model Driven Engineering Languages}} and {{Systems}}},
  author = {Ra{\c t}iu, Cosmina Cristina and Assun{\c c}{\~a}o, Wesley K. G. and Haas, Rainer and Egyed, Alexander},
  year = 2022,
  month = oct,
  pages = {76--86},
  publisher = {ACM},
  address = {Montreal Quebec Canada},
  doi = {10.1145/3550355.3552446},
  urldate = {2026-02-03},
  isbn = {978-1-4503-9466-6},
  langid = {english}
}

@misc{incose2022vision,
  author       = {{International Council on Systems Engineering (INCOSE)}},
  title        = {Challenges -- {Systems Engineering Vision 2035}},
  year         = {2022},
  howpublished = {\url{https://sevisionweb.incose.org/challenges}},
  note         = {Accessed 17 November 2026}
}

@article{breitbart1991rigorous,
  title={On rigorous transaction scheduling},
  author={Breitbart, Yuri and Georgakopoulos, Dimitrios and Rusinkiewicz, Marek and Silberschatz, Abraham},
  journal={IEEE Transactions on Software Engineering},
  volume={17},
  number={9},
  pages={954},
  year={1991},
  publisher={IEEE Computer Society}
}

@article{rosenkrantz1978system,
  title={System level concurrency control for distributed database systems},
  author={Rosenkrantz, Daniel J and Stearns, Richard E and Lewis, Philip M},
  journal={ACM Transactions on Database Systems (TODS)},
  volume={3},
  number={2},
  pages={178--198},
  year={1978},
  publisher={ACM, New York, NY, USA}
}

@article{tay1985mean,
  title={A mean value performance model for locking in databases: The no-waiting case},
  author={Tay, YC and Suri, Rajan and Goodman, Nathan},
  journal={Journal of the ACM (JACM)},
  volume={32},
  number={3},
  pages={618--651},
  year={1985},
  publisher={ACM, New York, NY, USA}
}
\end{document}